\documentclass[10pt,aps,pre,onecolumn,nopacs,letterpaper,superscriptaddress,longbibliography]{revtex4-2} 

\usepackage{amsthm,amsmath,amsfonts,amssymb}
\usepackage{newtxtext}
\usepackage{newtxmath}
\usepackage{graphicx}
\usepackage{bm}
\usepackage{hyperref}
\usepackage[colorinlistoftodos]{todonotes}
\usepackage{xcolor}
\usepackage{quotes}
\usepackage{cleveref}
\usepackage{booktabs}
\usepackage[ruled,algo2e]{algorithm2e} 

\definecolor{goodblue}{RGB}{0, 91, 187}
\hypersetup{
  colorlinks=true,
  allcolors=goodblue,
  urlcolor=goodblue,
  citecolor=goodblue,
  pdfborder={0 0 0},
  breaklinks=true,
}

\newcommand{\abstractText}{
Many empirical complex systems contain interactions of arbitrary size, known as higher-order interactions; such systems are naturally represented by hypergraphs. The hypergraph configuration model can generate synthetic hypergraphs with specified node degree and edge size sequences, which is useful as a null model for empirical networks. We offer two methodological contributions for applying this model in data analysis. First, we develop a statistically robust Markov chain Monte Carlo (MCMC) sampling method, providing statistical tests to estimate the burn-in time (steps to reach approximate stationarity) and sampling gap (spacing between uncorrelated samples). When these statistical tests are computationally infeasible, we provide heuristic estimates for these parameters: run $100m$ MCMC steps before taking the first sample and then sample every $30m$ steps, where $m$ is the number of hyperedges. Second, we develop a workflow for using hypergraph configuration models when one wishes to specify a target pair of node degree and edge size distributions. The problem when using distributions is that samples from these distributions may not be realizable, in the sense that no hypergraph exists with the given sequences. For common distributional pairs, we quantify how often they are realizable. For those that are not, we offer a simple algorithm for ``repairing'' pairs of unrealizable sequences. We show that our repair algorithm matches target distributions more closely than common alternatives, and that these approaches have measurable consequences for dynamical processes modeled on them.
}

\newcommand{\titleText}{
    Sampling from the hypergraph configuration model
}

\newcommand{\acknowledgementsText}{
    N.W.L. acknowledges support from the University of Virginia Prominence-to-Preeminence (P2PE) STEM Targeted Initiatives Fund, SIF176A Contagion Science and from the National Institutes of Health 1P20 GM125498-01 Centers of Biomedical Research Excellence Award. 
    P.S.C. acknowledges support from the National Science Foundation Division of Mathematical Sciences under award DMS-2407058.
    Y.L. and P.S.C. acknowledge computational support enabled by the National Science Foundation under award BCS-1827373. 
    The authors are grateful to Upasana Dutta, Shelby Kimmel, and Becky Tang for helpful conversations.
    N.W.L. and P.S.C. are grateful to the Duclos \& Thompson Farm in Weybridge, Vermont for support conducive to productive collaboration.
    The authors acknowledge Research Computing (rc.virginia.edu) at the University of Virginia for providing computational resources and technical support that contributed to the results reported in this publication.
}

\newcommand{\degree}{d}
\newcommand{\degreesequence}{\mathbf{d}}

\newcommand{\edgesize}{s}
\newcommand{\edgesizesequence}{\mathbf{s}}

\newcommand{\configspace}{\mathcal{H}}

\newcommand{\matrixspace}{\mathcal{M}}
\newcommand{\bM}{\mathbf{M}}

\newcommand{\paren}[1]{\left(#1\right)}
\newcommand{\braces}[1]{\left\{#1\right\}}
\newcommand{\brackets}[1]{\left[#1\right]}
\newcommand{\abs}[1]{\left|#1\right|}
\newcommand{\average}[1]{\langle #1\rangle}

\newcommand{\vones}{\mathbf{1}}

\newcommand{\configurationmodel}{\mu}

\newcommand{\gap}{\sigma}
\newcommand{\burn}{\beta}

\crefname{thm}{theorem}{theorems}
\crefname{algocf}{alg.}{algs.}
\Crefname{algocf}{Algorithm}{Algorithms}
\crefname{definition}{definition}{definitions}
\Crefname{definition}{Definition}{Definitions}
\Crefname{proposition}{Proposition}{Propositions}
\crefname{proposition}{proposition}{propositions}
\Crefname{prop}{Proposition}{Propositions}
\crefname{prop}{proposition}{propositions}

\definecolor{lightblue}{rgb}{0.678, 0.847, 0.902}
\definecolor{lightgreen}{rgb}{0.678, 0.847, 0.678}

\AddToHook{cmd/appendix/before}{%
    \crefalias{section}{appendix}%
    \crefalias{subsection}{appendix}
}

\newtheoremstyle{theorem}{6pt}{6pt}{\rm}{}{\sffamily}{ }{ }{}
\theoremstyle{theorem}
\newtheorem{theorem}{\sc Theorem}[section]

\newtheoremstyle{definition}{6pt}{6pt}{\rm}{}{\sffamily}{ }{ }{}
\theoremstyle{definition}
\newtheorem{definition}[theorem]{\sc Definition}

\newtheorem{proposition}[theorem]{\sc Proposition}

\begin{document}
    \title{\titleText}

    \author{Nicholas Landry}
    \email{nicholas.landry@virginia.edu}
    \affiliation{Department of Biology, University of Virginia, Charlottesville, Virginia 22903, USA}
    \affiliation{School of Data Science, University of Virginia, Charlottesville, Virginia 22903, USA}
    \affiliation{Vermont Complex Systems Institute, University of Vermont, Burlington, Vermont 05405, USA}

    \author{Yifei Luo}
    \affiliation{Department of Computer Science, Middlebury College, Middlebury, Vermont 05753, USA}
    \affiliation{Department of Computer Science, Yale University, New Haven, Connecticut, 06520, USA}

    \author{Philip S. Chodrow}
    \email{pchodrow@middlebury.edu}
    \affiliation{Department of Computer Science, Middlebury College, Middlebury, Vermont 05753, USA}

    \begin{abstract}
        \abstractText{} 
    \end{abstract}

    \maketitle



\section{\label{sec:introduction} Introduction}

    Generative network models are widely useful in network science because of their ability to generate synthetic networks with tunable structure. 
    These models can be used, for example, to derive analytical predictions of network structure or dynamics, to quantify the statistical significance of empirical network structure, and to test novel network algorithms.
    There exist many generative network models which display various structural features, such as degree heterogeneity, density,  assortativity, community structure, and core-periphery structure. 
    \emph{Configuration models} \cite{bollobas_probabilistic_1980} are a class of generative network model which feature tunable degree heterogeneity and no other structural features; they are often referred to colloquially as ``random graphs with fixed degree sequences.''

    In their original form, configuration models describe ensembles of dyadic graphs. 
    Much recent attention, however, has focused on the structure of so-called \emph{higher-order} or \emph{polyadic} networks, which contain interactions of arbitrary size. 
    These networks are naturally represented by hypergraphs, which are generalizations of graphs in which edges can contain any number of nodes.
    Many empirical systems contain such interactions, including social media platforms~\cite{smith_blue_2026}, co-authorship networks~\cite{guimera_team_2005, patania_shape_2017,juul_hypergraph_2024}, chemical reactions~\cite{jost_hypergraph_2019}, and co-habitation and mutualism in ecosystems~\cite{bascompte_nested_2003,bastolla_architecture_2009}.
    Polyadic interactions support a unique array of structural properties, including non-trivial edge intersections~\cite{chodrow_configuration_2020,aksoy_hypernetwork_2020,lee_how_2021}, edge inclusions~\cite{larock_encapsulation_2023,landry_simpliciality_2024}, higher-order motifs~\cite{lotito_higherorder_2022,lee_hypergraph_2020}, and variation in structural measures across different scales of interaction \cite{landry_filtering_2024,kovalenko_vector_2022}.
    Many generative models have been proposed for these features, including degree heterogeneity~\cite{saracco_randomizing_2015,kaminski_clustering_2019,landry_effect_2020}, degree assortativity~\cite{landry_hypergraph_2022}, community structure~\cite{landry_opinion_2023,chodrow_generative_2021,aksoy_measuring_2017}, intersections \cite{he2025edge}, simpliciality~\cite{barrett_counting_2025}, and spatial patterns~\cite{turnbull_latent_2023}.
    Our focus here is on hypergraph generalizations of configuration models, which like their dyadic cousins can isolate degree and edge-size heterogeneity without imposing any other \emph{a priori} structural features. 
    Several variants exist, including models for undirected hypergraphs~\cite{chodrow_configuration_2020}, directed~\cite{kraakman_uniformly_2026} and annotated~\cite{chodrow_annotated_2020} hypergraphs, and simplicial complexes~\cite{courtney_generalized_2016, young_construction_2017}.
    We restrict ourselves in  this work to configuration models for undirected hypergraphs as proposed by Chodrow~\cite{chodrow_configuration_2020}, although many of our methods are extensible to other model variants. 

    Formally, a hypergraph $H = (V, E)$ consists of a set of nodes $V$ and a multiset of hyperedges $E$.
    Each hyperedge $e \in E$ is a subset of nodes: $e \subseteq V$.
    Our definitions of $e$ as a set and $E$ as a multiset entail that our hypergraphs may contain \emph{multiedges} (multiple distinct hyperedges which contain the same set of nodes) but not \emph{loopy hyperedges} (hyperedges which contain the same node multiple times).
    We let $n = \abs{V}$ and $m = \abs{E}$.
    The \emph{degree} $d_i$ of node $i \in V$ is the number of edges which contain $i$, and the size $s_j$ of edge $e_j \in E$ is the number of nodes contained in edge $j$, i.e., $s_j = |e_j|$.
    The \emph{degree sequence} of $H$ is the vector containing all of the nodal degrees, i.e., $\degreesequence = [d_1, \dots, d_n]^\top$ and the \emph{edge size sequence} is the vector containing all of the edge sizes, i.e., $\edgesizesequence = [s_1, \dots, s_m]^\top$.

    We now define the hypergraph configuration model on which we will focus in this work. 
    This model, which we hereafter refer to as ``the'' hypergraph configuration model, corresponds to the ``stub-labeled hypergraph configuration model'' of Chodrow~\cite{chodrow_configuration_2020}, which in turn is equivalent to a model for bipartite graphs due to Kannan~\cite{kannan_simple_1999}.
    \footnote{
        Following the seminal work of Fosdick et al.~\cite{fosdick_configuring_2018}, Chodrow~\cite{chodrow_configuration_2020} distinguishes between this ``stub-labeled'' model and a ``vertex-labeled'' model which is simply uniform on the space $\configspace_{\degreesequence, \edgesizesequence}$.
        We refer the interested reader to both works for further discussion. 
        Our attention on the stub-labeled model here reflects in part the computational difficulties associated with sampling vertex-labeled models for large hypergraphs. 
        Our methods are, however, in principle extensible to vertex-labeled models, illustrated in the dyadic graph case by Dutta et al.~\cite{dutta_sampling_2024}. 
        } 
    \begin{definition}[Hypergraph configuration model]
        Let $\configspace_{\degreesequence, \edgesizesequence}$ be the set of all hypergraphs with degree sequence $\degreesequence$ and edge size sequence $\edgesizesequence$.
        The \emph{hypergraph configuration model} $\configurationmodel_{\degreesequence, \edgesizesequence}$ is a probability distribution over $\configspace_{\degreesequence, \edgesizesequence}$ such that $\configurationmodel_{\degreesequence, \edgesizesequence}(H)$ is proportional to the number of configurations which realize the hypergraph $H$ under bipartite stub-matching. 
    \end{definition}
    To perform bipartite stub-matching, we initialize a set of $n$ nodes where each node $i$ has $\degree_i$ stubs and a set of $m$ edges where each edge $j$ has $\edgesize_j$ stubs.
    A ``configuration'' is a perfect matching of the $n$ node-stubs to the $m$ edge-stubs. 
    The hypergraph corresponding to a configuration is obtained by erasing the stub labels and taking node $i$ to be present in edge $e$ when any of $i$'s stubs are matched to any of $e$'s stubs.
    Importantly, a single hypergraph can be realized by many different configurations; the (stub-labeled) hypergraph configuration model upon which we focus here weights hypergraphs by their corresponding number of configurations. 

    Stub-matching, while important in the definition of the configuration model $\configurationmodel_{\degreesequence, \edgesizesequence}$, is often impractical for sampling. 
    In Bollob\'as' original formulation \cite{bollobas_probabilistic_1980}, we take pairs of stubs uniformly at random and match them to form edges; following the same process in the context of hypergraphs can lead to the formation of loopy edges. 
    These artifacts can be avoided by sampling using Markov-chain Monte Carlo (MCMC), where different edges or nodes are iteratively re-assigned, starting from an initial network, to move through $\configspace_{\degreesequence, \edgesizesequence}$ \cite{fosdick_configuring_2018}. 
    The aim of MCMC is to sample a sequence of random hypergraphs $H_1, H_2, \dots$ which are approximately independent and identically distributed according to $\configurationmodel_{\degreesequence, \edgesizesequence}$, with two stipulations.
    To ensure that the samples are approximately identically distributed according to $\configurationmodel_{\degreesequence, \edgesizesequence}$, we must wait to draw the first sample $H_1$ until the Markov chain has ``mixed'' sufficiently, i.e., until the distribution of $H_t$ is sufficiently close to $\configurationmodel_{\degreesequence, \edgesizesequence}$; this period is called the \emph{burn-in time}.
    Failure to do so can lead to samples which are statistically different from the configuration model. 
    To ensure that the samples are approximately independent, we must also wait some number of iterations \emph{between} samples to reduce the impact of autocorrelation; this period is called the \emph{sampling gap}.

    A challenge for the application of MCMC is that the burn-in time and sampling gap are not known \emph{a priori} and must be estimated.
    Some progress has been made in the context of dyadic graphs. 
    Polynomial upper bounds on mixing times, related to the burn-in period,  exist for dyadic graphs \cite{greenhill_switch_2018,erdos_mixing_2022}; these bounds are typically very high degree in the problem size and are therefore of limited practical relevance. 
    The authors are not currently aware of any analogous mixing time bounds for hypergraph edge-swap Markov chains, the development of which would be of at least theoretical interest. 
    Dutta et al.~\cite{dutta_sampling_2024} propose heuristics for determining the burn-in and sampling gaps, which are more practical than the theoretical bounds described above. 
    These heuristics are based on computational experiments on empirical data, using stationarity diagnostics for time-series of statistics of edge-swap Markov chains to declare the chain to be mixed. 
    Neal~\cite{neal_stopping_2025} describes a method for sampling from the bipartite configuration model using double-edge swaps where the heuristic for convergence is based on the distribution of Hamming distances between the starting network and an ensemble of sampled networks.
    This, unfortunately, requires generating an ensemble of sampled networks, which may be undesirable if one simply desires a single configuration model hypergraph.

    \begin{figure*}[t]
        \centering
        \includegraphics[width=\linewidth]{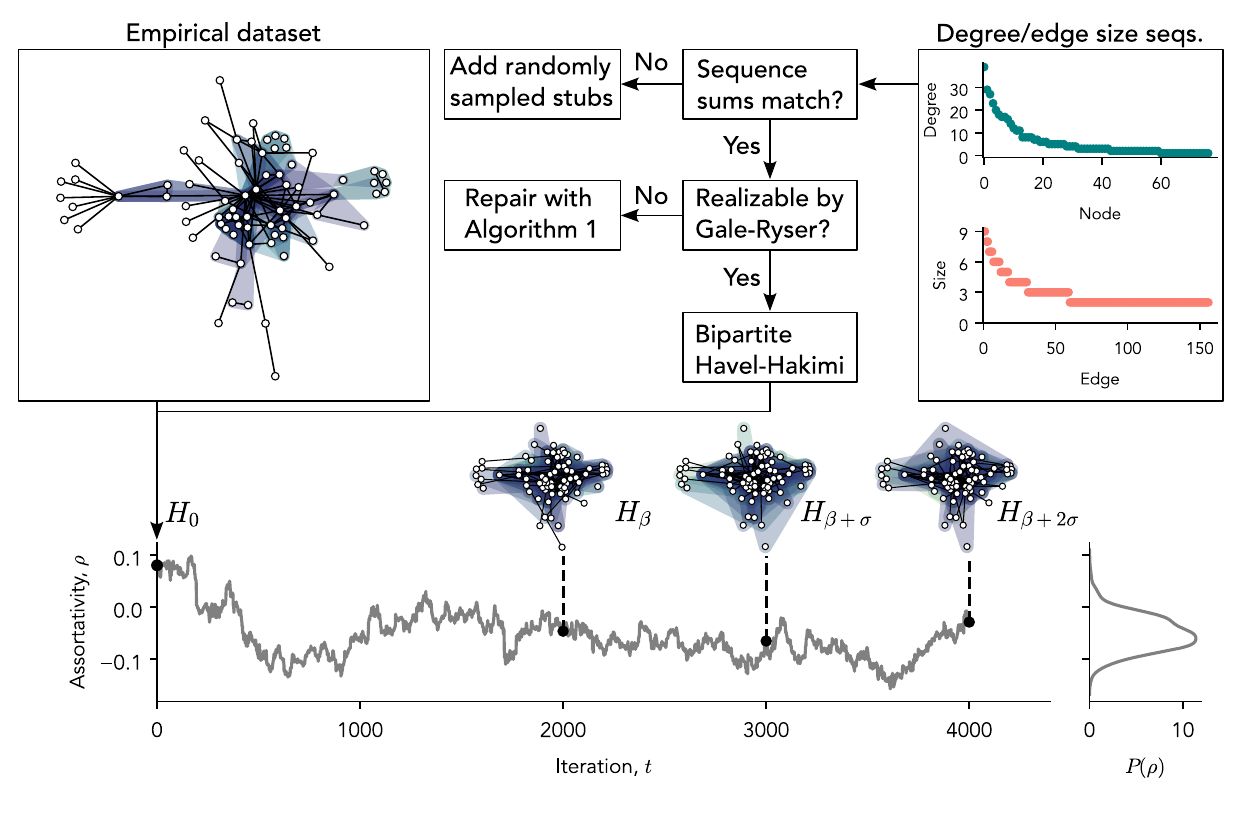}
        \caption{
            \textbf{Schematic illustration of our configuration-model sampling pipeline.} 
            Our proposed pipeline begins with either an empirical starting hypergraph $H_0$ (top left) or a specified pair of degree and edge-size sequences $(\degreesequence, \edgesizesequence)$ (top right). 
            In the case that $H_0$ is given, we may proceed directly to MCMC sampling (bottom). 
            In the case that a pair of sequences is given, we first perform two checks and possible repair steps. 
            First, if the sums of $\degreesequence$ and $\edgesizesequence$ do not match, we randomly add stubs to the sequence with the smaller sum.
            If the sums match but the sequences are still not realizable, we apply Algorithm~\ref{alg:fix} to the edge size sequence to obtain a realizable pair $(\degreesequence, \edgesizesequence')$.
            We then use the Havel-Hakimi algorithm to construct an initial hypergraph $H_0$ from this realizable pair. 
            Having obtained $H_0$, we perform edge shuffles and track an order parameter, which we use to assess convergence. 
            In the figure, we illustrate the burn-in period $\burn$ and the sampling gap $\gap$. The hypergraphs $H_{\burn}$, $H_{\burn+\gap}$, and $H_{\burn+2\gap}$ sampled from this Markov chain can then be used for ensemble simulations or hypothesis testing.}
        \label{fig:illustration}
    \end{figure*}

    Our purpose in the present work is to support and motivate the use of configuration model sampling in data analysis and simulation studies. 
    Towards such applications, our first major contribution is to extend the heuristics of Dutta et al.~\cite{dutta_sampling_2024} to the setting of configuration model hypergraphs.
    We implement a pipeline for estimating the burn-in time and sampling gap for a given hypergraph, compute our estimates on a wide range of empirical hypergraphs, and provide linearly-scaling approximate upper bounds for these quantities which can be used in lieu of the full pipeline when computational resources are limited.
    We then go on to emphasize the value of configuration model sampling in application through a case study.
    In this study, we consider a common problem--\emph{distributional sampling}--in which we aim to sample a hypergraph whose empirical degree and edge-size distributions are close to a target pair of \emph{distributions} $p_\degree$ and $p_\edgesize$ (rather than exact sequences $\degreesequence$ and $\edgesizesequence$).
    This problem is common in theoretical studies of random networks and dynamics on networks; configuration models offer one approach.
    As we show, configuration model sampling can produce hypergraphs which are closer to the target distributions than several commonly used alternatives, with consequences for dynamical processes unfolding on these hypergraphs.
    To promote the broader use of our methods, we build them atop the XGI package for higher-order network analysis in Python \cite{landry_xgi_2023} and make them publicly available~\cite{landry_code_2026}. 

    We proceed as follows. 
    In \Cref{sec:four-tasks}, we review four distinct computational tasks associated with configuration models and describe historical approaches to each.
    These tasks include the configuration model sampling and distributional sampling problems, as well as two upstream prerequisites: the realizability and construction problems. 
    We continue in \Cref{sec:Methods} by describing several novel methods for approaching the configuration-model sampling and distributional sampling problems.
    Towards the distributional sampling problem, we first describe a method in \Cref{sec:fixing} for ``editing'' a nonrealizable pair $\degreesequence$ and $\edgesizesequence$ to enforce realizability, after which one may construct a hypergraph $H$ whose degree and edge-size sequences approximately match the target distributions.
    As we show in \Cref{sec:case-study}, this workflow produces hypergraphs with higher fidelity to the target distributions than alternatives such as bipartite stub-matching and Chung-Lu models. 
    Furthermore, this higher fidelity leads to important qualitative differences in the critical behaviors of models of epidemic spread evolving on these hypergraphs. 
    Towards the configuration-model sampling problem, in  \Cref{sec:mcmc-heuristics} we extend the heuristics of Dutta et al.~\cite{dutta_sampling_2024} for determining the number of iterations of Markov chain Monte Carlo (MCMC) sampling required to achieve samples which are (a) approximately distributed according to the configuration model $\configurationmodel_{\degreesequence, \edgesizesequence}$ and (b) approximately independent, which we refer to as the \emph{burn-in time} and \emph{sampling gap}, respectively.
    We later (\Cref{sec:sampling-gap,sec:burn-in}) experimentally compute estimates for the burn-in time and sampling gap for a variety of empirical hypergraphs and provide linearly-scaling heuristics for estimating these quantities in practice. 
    We illustrate this configuration-model sampling pipeline in \Cref{fig:illustration}. 
    This algorithm makes possible a workflow in which one samples a pair of sequences $\degreesequence$ and $\edgesizesequence$ from the target distributions $p_\degree$ and $p_\edgesize$, edits them for realizability, and then samples from the configuration model $\configurationmodel_{\degreesequence, \edgesizesequence}$. 
    We close in \Cref{sec:discussion} with reflections on our results and some suggestions for future work.

\section{Four Tasks for Configuration Models} \label{sec:four-tasks}

To perform data analysis, simulations, or any other task using the configuration model $\configurationmodel_{\degreesequence,\edgesizesequence}$, we must construct (at least) one sample hypergraph $H \sim \configurationmodel_{\degreesequence,\edgesizesequence}$.
We call this the \emph{(configuration model) sampling problem}. 
In the case that an initial hypergraph $H_0$ is given (as, for example, frequently occurs in data analysis), we may proceed directly via MCMC. 
In the case that $H_0$ is not given, but rather only the sequences $\degreesequence$ and $\edgesizesequence$ are given, we must first solve two upstream problems: the \emph{realizability problem} and the \emph{construction problem}.
The \emph{realizability problem} is to determine whether the set $\configspace_{\degreesequence, \edgesizesequence}$ is non-empty.
The \emph{construction problem} (sometimes also called the \emph{realization problem}) is to generate any valid element $H \in \configspace_{\degreesequence, \edgesizesequence}$; this element $H$ can then be used to initialize MCMC. 
We also consider a fourth problem, which we call \emph{distributional sampling}. 
The distributional sampling problem aims to construct a hypergraph $H$ whose empirical degree and edge-size distributions are close to a target pair of distributions $p_\degree$ and $p_\edgesize$ and which is otherwise random or unstructured. 
This problem is distinct from the configuration model sampling problem, but the latter is one commonly-used approach to solving the former.
One first generates sequences $\degreesequence$ and $\edgesizesequence$ from the target distributions $p_\degree$ and $p_\edgesize$, and then proceeds to address the realizability, construction, and sampling problems to produce the desired hypergraph. 
In this section we describe each of these problems in greater detail and review some historical approaches, starting with the upstream realizability and construction problems before proceeding to the downstream configuration model sampling and distributional sampling problems.

\subsection{The realizability problem: when is \texorpdfstring{$\configspace_{\degreesequence, \edgesizesequence}$}{the space of configuration model hypergraphs} non-empty?} \label{sec:realizability}

    Given a degree sequence $\degreesequence$ and an edge-size sequence $\edgesizesequence$, the realizability problem asks whether there exists a hypergraph $H$ such that the degree sequence of $H$ is $\degreesequence$ and the edge-size sequence of $H$ is $\edgesizesequence$; this is equivalent to asking whether $\configspace_{\degreesequence, \edgesizesequence}$ is non-empty.
    In this case, we call the pair $(\degreesequence, \edgesizesequence)$ \emph{realizable}.
    A complete solution to the realizability problem is supplied by the  Gale-Ryser theorem \cite{gale_theorem_1957,ryser_combinatorial_1957}, which may be viewed as an extension of the Erd\H{o}s-Gallai theorem \cite{erdos_maximal_1959} for realizability of degree sequences of dyadic graphs.\footnote{Our brief exposition of the Gale-Ryser theorem primarily follows that of Krause \cite{krause_simple_1996}.}  
    The Gale-Ryser theorem gives a criterion for the non-emptiness of the set 
    \begin{align*}
        \matrixspace_{\degreesequence, \edgesizesequence} = \braces{ \bM \in \braces{0,1}^{n \times m} \;\bigg| \;\bM\vones_{(m)} = \degreesequence, \; \vones_{(n)}^\top\bM = \edgesizesequence },
    \end{align*}
    where $\vones_{(n)}$ is the vector of ones with $n$ entries. 
    We can interpret $\matrixspace_{\degreesequence, \edgesizesequence}$ as the set of binary matrices with row sums equal to $\degreesequence$ and column sums equal to $\edgesizesequence$, which is bijective to $\configspace_{\degreesequence,\edgesizesequence}$.
    Assume that $\degreesequence$ and $\edgesizesequence$ are sorted in descending order.
    The \emph{conjugate} of $\edgesizesequence$ is the vector $\edgesizesequence^*$ with entries 
    \begin{align}
        \edgesize^*_x = \abs{\braces{j \ | \ \edgesize_j \geq x}} \label{eq:conjugate}\;.
    \end{align}

    \begin{theorem}[Gale-Ryser] \label{thm:gale-ryser}
        The pair $(\degreesequence, \edgesizesequence)$ is realizable if and only if 
        \begin{align}
            \sum_{x=1}^i \degree_x \leq \sum_{x=1}^{i} \edgesize_x^* \label{eq:gale-ryser}
        \end{align}
        for all $1 \leq i \leq n \vee m$. 
    \end{theorem}
    In \Cref{eq:gale-ryser}, we assume that $\degree_x = 0$ for $x > \bar{d}$ and $\edgesize_x^* = 0$ for $x > \bar{\edgesize}$.
    
    \Cref{thm:gale-ryser} fully solves the realizability problem, but leaves open a related question. 
    Suppose that $\degreesequence$ and $\edgesizesequence$ satisfy the property that $\degreesequence^\top \vones_{(n)} = \vones_{(m)}^\top \edgesizesequence$, i.e. the number of ``stubs'' emanating from nodes matches the number of stubs emanating from edges, but that the pair is not realizable. 
    Is it possible to quantify how \emph{far} this pair is from being realizable, or to construct a new pair $(\degreesequence', \edgesizesequence')$ which is both realizable and ``close'' to the original pair $(\degreesequence, \edgesizesequence)$ in some sense?
    These questions arise in the setting of distributional sampling, where $\degreesequence$ and $\edgesizesequence$ may be drawn from target distributions $p_\degree$ and $p_\edgesize$ and therefore not guaranteed to be realizable. 
    We return to these questions in \Cref{sec:fixing}. 
    
\subsection{The construction problem: how can I obtain an element of \texorpdfstring{$\configspace_{\degreesequence, \edgesizesequence}$}{the space of configuration model hypergraphs}?}

    Historically, configuration-type models were introduced alongside the idea of \emph{stub-matching} constructions \cite{bollobas_probabilistic_1980}; see Fosdick et al. \cite{fosdick_configuring_2018} for a review. 
    In classical stub-matching for the graph configuration model, each node of degree $\degree$ is assigned $\degree$ \emph{stubs} or \emph{half-edges}, which are then paired to other stubs in order to form edges. 
    This process can be naturally generalized to the setting of hypergraphs using a bipartite representation (provided that the pair is realizable): each edge of size $\edgesize$ is assigned $\edgesize$ stubs; each of these stubs must then be matched to a node-stub \cite{chodrow_configuration_2020}. 
    Both graph and hypergraph stub-matching may produce configurations in which multiple edges contain exactly the same sets of nodes (multiedges, which we do consider in this paper) or in which a single edge contains the same node multiple times (self-loops, which we do not consider in this paper).
    Because of this, stub-matching is not guaranteed to produce an element of $\configspace_{\degreesequence, \edgesizesequence}$. 
    Post-processing may be necessary in order to produce such an element.

    The original proofs of \Cref{thm:gale-ryser} supplied by Gale \cite{gale_theorem_1957} and Ryser \cite{ryser_combinatorial_1957} are constructive in nature and therefore define algorithms for solving the construction problem. 
    Both algorithms, however, are considerably more complicated than necessary if all that is required is a single valid element of $\configspace_{\degreesequence, \edgesizesequence}$.
    A simpler approach can be obtained by extending the Havel-Hakimi algorithm~\cite{havel_poznamka_1955,hakimi_realizability_1962} to hypergraphs via bipartite representations. 
    This algorithm proceeds  by greedily matching the highest-degree vertices to the next highest-degree vertices until all required edges are formed.
    West~\cite{west_introduction_2001} supplies a recursive criterion for realizability which can be viewed as a Havel-Hakimi approach for constructing bipartite graphs. 
    This criterion defines a simple algorithm for solving the construction problem given a graphical pair. 
    \begin{theorem}[\cite{west_introduction_2001}] \label{prop:construction}
        Assume that both $\degreesequence$ and $\edgesizesequence$ are sorted in descending order.
        The pair $(\degreesequence, \edgesizesequence)$ is graphical if and only if the pair $(\degreesequence', \edgesizesequence')$ is graphical, where $\degreesequence'$ is obtained by deleting the first entry of $\degreesequence$ and by subtracting 1 from each of the first $d_1$ entries of $\edgesizesequence$.
    \end{theorem}
    A simple proof of this proposition is supplied by Arafat et al. \cite{arafat_construction_2020}. 
    These authors propose a corresponding algorithm (Alg. 1) which leverages \Cref{prop:construction}, forming hyperedges one at a time by forming the largest hyperedges out of appropriate numbers of the highest-degree nodes, as well as a randomized version (Alg. 2) which has nonzero probability to produce any element of $\configspace_{\degreesequence, \edgesizesequence}$.
    We describe Alg. 1 from Ref.~\cite{arafat_construction_2020} in Algorithm~\ref{alg:bipartite_havel_hakimi} in \Cref{sec:bipartite_havel_hakimi}. 
    This algorithm is very similar to one proposed by Erd\H{o}s et al. \cite{erdos_simple_2010} for the construction of directed graphs with prescribed in- and out-degree sequences.

\subsection{The configuration-model sampling problem: how can I sample a uniformly random element of \texorpdfstring{$\configspace_{\degreesequence, \edgesizesequence}$}{the space of configuration model hypergraphs}?} \label{sec:sampling-problem}

    The configuration-model sampling problem asks us to generate one or more hypergraphs $H \sim \configurationmodel_{\degreesequence, \edgesizesequence}$. 
    A feature of stub-matching methods \cite{bollobas_probabilistic_1980,chodrow_configuration_2020} is that, when these methods indeed produce \emph{any} element $H \in \configspace_{\degreesequence, \edgesizesequence}$, that element $H$ is indeed exactly uniformly distributed over $\configspace_{\degreesequence, \edgesizesequence}$; that is, $H\sim \configurationmodel_{\degreesequence, \edgesizesequence}$. 
    This property follows from the fact that stub-matching, conditioned on producing a valid hypergraph, is equivalent to uniformly sampling from the set of all configurations. 
    Stub matching, however, can fail by generating loopy edges. 
    Rejection sampling can be used to discard loopy hypergraphs until a nonloopy hypergraph is obtained, and it is possible to give lower bounds on the probability of nonloopiness \cite{angel_limit_2019}. 
    Both the theoretical lower bounds and the experimental rates of nonloopiness, however, are often impractical and point to the need to construct and then reject an infeasible number of samples. 
    
    In the setting of graphs, Fosdick et al.~\cite{fosdick_configuring_2018} proposed a family of edge-swap Markov Chain Monte Carlo (MCMC) algorithms; the curveball algorithm \cite{verhelst_efficient_2008} offers an alternative MCMC approach. 
    More complex Markov chain samplers, which perform multiple sets of swaps simultaneously, have also been considered \cite{strona_fast_2014,carstens_proof_2015,carstens_speeding_2018}. 
    In each case, the algorithm defines a Markov chain on the space of graphs with the given degree sequence, and the transitions are designed so that the stationary distribution of the chain is uniform over this space.
    As the algorithm progresses, samples from the algorithm converge in distribution to samples from a target configuration model variant over graphs; that is, $H \sim \configurationmodel_{\degreesequence, \edgesizesequence}$ for graphs.   
    Chodrow~\cite{chodrow_configuration_2020} generalized edge-swap MCMC for sampling from $\configurationmodel_{\degreesequence, \edgesizesequence}$ to hypergraphs, while Kraakman and Stegehuis~\cite{kraakman_hypercurveball_2025} offer a parallel generalization for the curveball algorithm. 
    Dyer et al.~\cite{dyer_sampling_2021} consider the problem of uniformly sampling from the set of $s$-regular hypergraphs (in which all edges have size $s$), providing an MCMC algorithm and several theoretical guarantees. 
    As described in \Cref{sec:introduction}, however, the burn-in time and sampling gap for these MCMC methods are not known \emph{a priori} and must be estimated for practical use.

\subsection{The distributional sampling problem: how can I generate a hypergraph with degree and edge-size distributions close to target distributions?} \label{sec:distributional-sampling-problem}

    The distributional sampling problem supplies us with a pair of target \emph{distributions} $p_\degree$ and $p_\edgesize$ over degrees and edge sizes, respectively. 
    The goal is to generate samples of hypergraphs whose empirical degree and edge-size distributions match these target distributions.
    The distributional sampling problem most frequently arises when performing simulation studies to validate theoretical results derived in terms of $p_\degree$ and $p_\edgesize$.
    Famous results in network science, including the argument for the lack of an epidemic threshold in dyadic graphs with power-law degree distributions \cite{pastor-satorras_epidemic_2001}, rely on mean-field arguments incorporating assumptions about graph structure expressed via the distribution $p_\degree$.
    Validating these arguments via simulation requires generating typical networks with the approximate degree distribution $p_\degree$ assumed, which is exactly the distributional sampling problem for dyadic graphs.

    The distributional sampling problem is unlike the realizability and construction problems in that solutions are always approximate. 
    Many approaches to the distributional sampling problem begin by first sampling a pair of sequences $\degreesequence$ and $\edgesizesequence$ from the target distributions $p_\degree$ and $p_\edgesize$. 
    One then uses these sequences to construct a hypergraph $H$. 
    Since the aim of the distributional sampling problem is to match the \emph{distributions} $p_\degree$ and $p_\edgesize$ rather than the sequences themselves, the construction of $H$ need not enforce rigid agreement between the target sequences and the realized sequences of $H$.
    If one indeed wishes to enforce this agreement (and provided the pair $\degreesequence$ and $\edgesizesequence$ is realizable), one may then sample from the configuration model $\configurationmodel_{\degreesequence, \edgesizesequence}$ using the methods described above. 
    If the pair is not realizable, configuration model sampling first requires editing the pair to enforce realizability (discussed further in \Cref{sec:fixing}).
    There are also alternatives. 
    One approach is given by \emph{edited bipartite stub matching}: we perform stub-matching on a bipartite graph \cite{newman_random_2001} and then remove any edges that would create self-loops in the resulting hypergraph.
    Such editing means that we are likely not to preserve $\degreesequence$ and $\edgesizesequence$ exactly. 
    Another approach is to use a Chung-Lu type model \cite{chung_average_2002} extended to hypergraphs, an extension which may be performed either directly \cite{kaminski_clustering_2019} or via bipartite graphs \cite{barber_modularity_2007,aksoy_measuring_2017}. 
    This model preserves the degree and edge-size sequences \emph{in expectation} rather than exactly. 
    Both approaches are acceptable in the context of the distributional sampling problem since the goal is to match the distributions $p_\degree$ and $p_\edgesize$ rather than the sequences themselves.

\section{\label{sec:Methods} Methods}

    We now describe our two methodological contributions for sampling from the hypergraph configuration model. 
    Towards the realizability problem, we describe a method for ``repairing'' an unrealizable pair of degree and edge-size sequences to produce a nearby realizable pair, which can then be used to construct a hypergraph $H$ and initialize MCMC.
    Towards the configuration model sampling problem, we generalize the heuristics of Dutta et al.~\cite{dutta_sampling_2024} to hypergraphs, providing a practical method for estimating the burn-in time and sampling gap for MCMC sampling from $\configurationmodel_{\degreesequence, \edgesizesequence}$.

\subsection{Repairing unrealizable pairs} \label{sec:fixing}

    We consider the problem of modifying a pair of nongraphical degree and edge-size sequences $(\degreesequence, \edgesizesequence)$  to produce a new graphical pair $(\degreesequence, \edgesizesequence')$.
    We assume that
    \begin{align}
        \vones_{(n)}^\top \degreesequence = \edgesizesequence^\top \vones_{(m)}\;, \label{eq:stub-compatibility}
    \end{align}
    which implies a compatible number of node- and edge-stubs. 
    \begin{definition}[Unrealizability] \label{def:unrealizability}
        Let $I(\degreesequence, \edgesizesequence) = \braces{1 \leq i \leq n \vee m \ | \ \sum_{x=1}^i \degree_x > \sum_{x=1}^{i} \edgesize_x^*}$ be the set of indices $i$ for which the Gale-Ryser condition \eqref{eq:gale-ryser} is violated.
        Then, the \emph{unrealizability score} $u$ of the pair $(\degreesequence, \edgesizesequence)$ is 
        \begin{align}
            u(\degreesequence, \edgesizesequence) = \sum_{i \in I(\degreesequence, \edgesizesequence)} \sum_{x=1}^i \paren{\degree_x -  \edgesize_x^*} \label{eq:unrealizability}\;.
        \end{align}
    \end{definition}
    By construction, the pair $(\degreesequence, \edgesizesequence)$  is realizable if and only if $u(\degreesequence, \edgesizesequence) = 0$, which is also equivalent to $I(\degreesequence, \edgesizesequence) = \emptyset$.
    We now describe an algorithm which, in each step, is guaranteed to strictly reduce $u(\degreesequence, \edgesizesequence)$, thereby producing a realizable pair at termination. 
    The core of the algorithm is simply to delete an edge of maximal size and then distribute its stubs to a set of smaller edges of appropriately-chosen size, a process which is easiest to describe by operating on the conjugate partition. 
    The procedure is outlined in \Cref{alg:fix}.

    \begin{algorithm2e} 
        \caption{Repair $\edgesizesequence$ (single step)}
        \label{alg:fix}
        \DontPrintSemicolon
        \KwIn{$(\degreesequence, \edgesizesequence)$}
        \KwOut{$\edgesizesequence'$}
        $I \gets I(\degreesequence,\edgesizesequence)$\;
        \If{$I = \emptyset$}{
            \KwRet $\edgesizesequence$\;
        }
        $j \gets \min I(\degreesequence,\edgesizesequence)$\;
        $\edgesizesequence^* \gets \mathrm{ConjugatePartition}(\edgesizesequence)$\;
        $\edgesize^*_{j} \gets \edgesize^*_{j} + 1$ \;
        $\bar{\edgesize} \gets \max \edgesizesequence$\;
        $s^*_{\bar{\edgesize}} \gets s^*_{\bar{\edgesize}} - 1$ \;
        \KwRet $\mathrm{ConjugatePartition}(\edgesizesequence^*)$\;
    \end{algorithm2e}

    \begin{proposition}
        Iterating \Cref{alg:fix} to convergence produces a modified edge size sequence $\edgesizesequence'$ such that the pair $(\degreesequence, \edgesizesequence')$ is realizable.
    \end{proposition}
    \begin{proof}
        The algorithm works by transferring a stub from the largest edge in $\edgesizesequence$ to a smaller edge, producing a new sequence $\edgesizesequence'$ with the property that 
        \begin{align}
            u(\degreesequence, \edgesizesequence) - u(\degreesequence, \edgesizesequence') =  \abs{I(\degreesequence, \edgesizesequence)}\;. \label{eq:fixing-lyapunov}
        \end{align}
        \Cref{eq:fixing-lyapunov} follows from noting that, if $\edgesizesequence'$ is the output of \Cref{alg:fix} called on $(\degreesequence, \edgesizesequence)$, then the new edge size sequence $\edgesizesequence'$ satisfies
        \begin{align*}
            \sum_{x = 1}^i \brackets{(s_x')^* - s_x^*} = 1
        \end{align*}
        for every $i \in I(\degreesequence, \edgesizesequence)$. 
        Iterating \Cref{eq:fixing-lyapunov} converges after a finite number of steps when $I(\degreesequence, \edgesizesequence) = \emptyset$, resulting in a realizable pair. 
    \end{proof}
    We use this algorithm in \Cref{sec:case-study} to produce realizable sequences from pairs of sequences sampled from target distributions $p_\degree$ and $p_\edgesize$ for distributional sampling.

\subsection{Heuristics for MCMC sampling from the hypergraph configuration model} \label{sec:mcmc-heuristics} 

    We now turn to the configuration model sampling problem, which asks us to sample one or more hypergraphs $H \sim \configurationmodel_{\degreesequence, \edgesizesequence}$.
    Markov chain Monte Carlo (MCMC) techniques have become standard for this task. 
    An MCMC method works by beginning with an initial hypergraph $H_0 \in \configspace_{\degreesequence, \edgesizesequence}$, which is then sequentially modified to produce a sequence of hypergraphs $H_0, H_1, H_2, \dots$, where each $H_t$ is obtained from $H_{t-1}$ via a random update, structured to ensure that (a) $H_t \in \configspace_{\degreesequence, \edgesizesequence}$ for all $t$ and (b) the stationary distribution of the Markov chain is uniform over $\configspace_{\degreesequence, \edgesizesequence}$.
    The simplest class of Markov chain samplers are \emph{edge-swap} Markov chains. 
    In each phase of an edge-swap chain, two edges $e_1,e_2 \in E$ are chosen, a  modification to produce new edges $e_1', e_2'$ is proposed, and then this modification is accepted (performed) with some probability.
    Two common examples of edge swaps are (1) whole-edge shuffles proposed by Chodrow~\cite{chodrow_configuration_2020} and (2) pairwise node swaps. 
    In the former case, we decompose $e_1$ and $e_2$ into three sets: (1) nodes only in edge $e_1$ (i.e., $a = e_1 \setminus e_2$), (2) nodes only in edge $e_2$ (i.e., $b = e_2 \setminus e_1$), and (3) nodes in both $e_1$ and $e_2$ (i.e., $c=e_1\cap e_2$).
    We then sample $|a|$ nodes from $a\cup b$ uniformly at random, denoted $a'$, and then set $b' = (a\cup b) \setminus a'$.
    Then the new edges are $e_1' = a' \cup c$ and $e_2' = b' \cup c$.
    When performing pairwise node swaps, we instead select two nodes $i\in e_1$ and $j \in e_2$ and then let $e_1' = (e_1\setminus i) \cup j$ and $e_2' = (e_2\setminus j) \cup i$.
    
    Pairwise node swaps possess several disadvantages. 
    First, when $i=j$, the two hyperedges remain unmodified. 
    Second, when $j\in e_1$, the edge sizes will not be preserved (unless a multiset is created), requiring us to reject the swap. 
    Third, this method tends to mix more slowly than whole-edge shuffles in computational practice. 
    In our experiments, we use whole-edge shuffles as our update rule, though we emphasize that our framework applies to any MCMC configuration model sampler, including those with different update rules \cite{dyer_sampling_2021,kraakman_uniformly_2026,kraakman_hypercurveball_2025}.\footnote{
        As described by Fosdick et al.~\cite{fosdick_configuring_2018}, there are several variations of configuration model which must be considered depending on structural constraints and whether one labels nodes or half-edges (stubs) for determining whether two graphs are identical.
        Sampling from some of these variations, such as the \emph{vertex-labeled} configuration model, requires that we perform certain swaps while rejecting others according to an acceptance probability. 
        Our proposed heuristics also apply to these variations.
        We do not illustrate them here in part due to the fact that MCMC sampling from vertex-labeled models is much more computationally intensive. 
        }
    We consider the standard application case in which one wishes to obtain $\ell \geq 1$ hypergraphs which are both (a) approximately identically distributed according to the uniform distribution over $\configspace_{\degreesequence, \edgesizesequence}$ and (b) approximately independent of one another.
    Condition (a) is usually satisfied by running the chain for a sufficiently long \emph{burn-in period} $\burn$. 
    The first sample taken is then $H_{\burn}$. 
    To satisfy (b), we then allow the chain to run for an interval between samples often called the \emph{sampling gap} $\gap$. 
    Our sampling procedure to collect $\ell$ samples when running the chain is then to collect the sequence 
    \begin{align*}
        H_{\burn}, H_{\burn + \gap}, H_{\burn + 2 \gap}, \dots, H_{\burn + (\ell-1) \gap}.
    \end{align*}
    Executing this procedure requires determination of appropriate values for $\burn$ and $\gap$, a topic to which we now turn. 

    Our approach to this problem is inspired by that of Dutta et al.~\cite{dutta_sampling_2024}. 
    The core of this approach is to consider a sequence of hypergraphs $H_0,H_1,H_2,\ldots$ sampled via MCMC, as well as a scalar summary statistic $s_0,s_1,s_2,\ldots$, where $s_t = s(H_t)$ is some function measuring hypergraph structure. 
    As our summary statistic, we use a measure of hypergraph degree assortativity. 
    There are several candidate assortativities for hypergraphs, including generalized Spearman coefficients~\cite{chodrow_configuration_2020}; dynamical assortativity~\cite{landry_hypergraph_2022}  and the related degree-size correlation matrix~\cite{landry_hypergraph_2022,sun_higherorder_2021}.
    For our summary statistic, we use the uniform hypergraph degree assortativity \cite{chodrow_configuration_2020}, which is a Spearman correlation coefficient computed across pairs of nodes sampled from the same hyperedge and then pooled across edges.
    The primary advantage of this assortativity over several others mentioned is that it can be easily updated in $O(1)$ time after each edge-swap, as detailed in \Cref{sec:assortativity-updates}. 
    
    We first use an autocorrelation test on the sequence of summary statistics to estimate the sampling gap. 
    We begin with an initial candidate sampling gap $\hat{\gap}_0$. 
    For each $\hat{\gap}$, we then test whether the autocorrelation in the sequence $s_0,s_{\hat{\gap}},s_{2\hat{\gap}},\ldots$ with lag $1$ is statistically distinguishable from a completely decorrelated sequence (assuming normality) at confidence $p = 0.05$.
    If it is not, then we set $\hat{\gap} \gets \hat{\gap} + \Delta \hat{\gap}$, where $\Delta \hat{\gap}$ is an increment. 
    We then repeat until the autocorrelation at lag $1$ is no longer statistically distinguishable from zero, and repeat this operation across multiple independent MCMC realizations. 
    In our experiments, we run 10 independent MCMC chains and declare convergence in our estimate $\hat{\gap}$ of the sampling gap when 9 of these chains fail to reject the null. 
    The effect of using these multiple chains is to make the sampling gap estimate larger and therefore more conservative. 

    Equipped with an estimate $\hat{\gap}$ of the sampling gap, we then estimate the burn-in period $\burn$. 
    Using the sequence of summary statistics $s_0, s_1, s_2,\ldots$, we aim to pick a threshold $\hat{\burn}$ past which non-stationarity in the sequence is not detectable.
    For this, we use a Dickey-Fuller Generalized Least Squares (DFGLS) test~\cite{elliott_efficient_1996}.
    The sampling gap gives us a timescale on which the structure of the hypergraph changes. 
    We therefore increment our estimate of the burn-in period in increments of $\hat{\gap}$; doing so both reduces computational burden and decreases the risk of spuriously failing to reject stationarity through excessive testing. 
    For a given sequence, we choose a candidate burn-in period $\hat{\burn}$ and perform the DFGLS test.
    If the test fails to reject stationarity at $p = 0.05$ confidence, then we declare $\hat{\burn}$ to be our estimate of the burn-in period. 
    If the test rejects stationarity, we set $\hat{\burn} \gets \hat{\burn} + \hat{\gap}$ and repeat the process until the test fails to reject stationarity, taking the corresponding $\hat{\burn}$ as our estimate of the burn-in period.
    The calculation of the burn-in period is much cheaper than the calculation of the sampling gap; $\mathcal{O}(m)$ compared with $\mathcal{O}(Cm^2)$
    We collect an ensemble of estimates from multiple independent chains.
    If one desires a simple estimate of the burn-in period, one can take the mean or maximum value from this ensemble. 
    In \Cref{fig:burn_in} below, we instead estimate heuristic trends in sampling gaps as functions of hypergraph properties, using the entire ensemble.

    An important limitation of using degree assortativity as our summary statistic is that it is undefined for $k$-regular hypergraphs (in which all nodes are incident to exactly $k$ edges). 
    In this special case, other metrics relying on higher degree moments such as simpliciality~\cite{landry_simpliciality_2024} or clustering coefficients~\cite{watts_collective_1998} may prove useful.

\section{Experiments \label{sec:results}}

\begin{figure*}[ht]
\centering
\includegraphics[width=\linewidth]{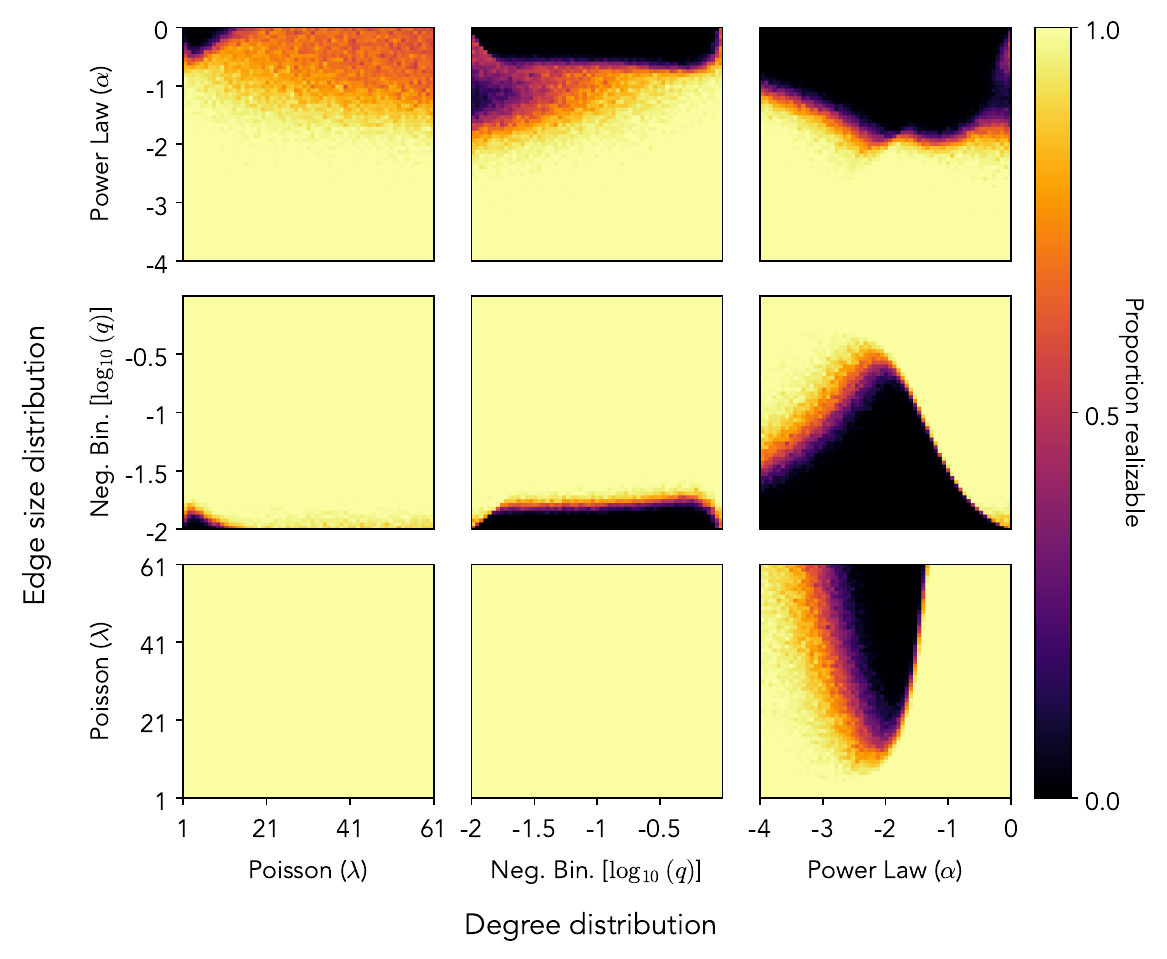}
\caption{
    \textbf{The realizability of degree and edge-size distribution pairs.} Here, the horizontal axis labels specify the type of degree distribution and the vertical axis labels specify the type of edge size distribution. Each plot quantifies the fraction of realizable sequence pairs for a given pair of distributions and a range of parameter values for each distribution.
}
\label{fig:realizability}
\end{figure*}
\subsection{Realizability and construction}

As discussed in \Cref{sec:realizability}, the Gale-Ryser algorithm provides a necessary and sufficient condition for the realizability of a degree-edge size sequence pair.
For a realizable pair, the bipartite Havel-Hakimi algorithm described in 
\Cref{sec:bipartite_havel_hakimi} and \Cref{alg:bipartite_havel_hakimi} allows one to construct a hypergraph with these sequences.
Here, we study several pairs of distributions frequently used by network scientists and quantify the fraction of realizable pairs sampled from these distributions.

We used the Gale-Ryser condition to assess whether a given sequence pair is realizable.
Here, we do not quantify the magnitude of a violation when the Gale-Ryser condition is not satisfied.
We considered three different distributions from which to sample both degrees and edge sizes: the Pareto or power law, the negative binomial, and the Poisson distributions, with their supports truncated to the integers $2, \dots, n$.
We constructed truncated distributions by calculating the probabilities at each value in the truncated range and then re-normalizing by the sum of these probabilities.
The truncated power law distribution is specified by the probability distribution $p(x; \alpha) \propto x^{\alpha}$, where $\alpha \leq 0$ is the power law exponent.
For this distribution, $\alpha$ controls the heterogeneity of the distribution; more negative $\alpha$ corresponds with a more homogeneous distribution and less negative $\alpha$ corresponds with a more heterogeneous distribution.
The truncated negative binomial distribution is specified by the probability distribution $p(x; q, r)\propto \binom{x + r - 1}{x} (1-q)^x q^r$. Here, we fixed $r=5$ and varied the success probability, $q$.
The truncated Poisson distribution is specified by $p(x; \lambda) \propto \lambda^x e^{-\lambda}/x!$ and we vary $\lambda$ to examine a relatively homogeneous distribution.
Because the binomial distribution is well-approximated by a Poisson distribution for large $n$, we omit it here.

For every possible pairing of distributions, we first sampled from the first distribution, which specifies the degree distribution, for a given parameter value.
We sampled $n=10^3$ degrees, one for each node, and calculated its sequence sum, $S_{\degreesequence}$.
Attempting to match the sequence sums in expectation, we set the number of edges equal to $m = n\langle \degree\rangle / \langle \edgesize\rangle$, where $\langle \degree \rangle$ and $\langle \edgesize\rangle$ are calculated from the truncated probability mass functions described above.
We then sampled $m$ edge sizes from the second distribution for a given parameter value and calculated its sequence sum, $S_{\edgesizesequence}$.
We then uniformly sampled $|S_{\degreesequence} - S_{\edgesizesequence}|$ node indices with replacement, and for each sample, we added one to that node's value in the sequence with the smaller sum (See \Cref{sec:uniform_fixes} for more details on the relative number of stubs added for each distributional pair).
While we also tried resampling according to the sampled degree, it was more computationally intensive and was less realizable (See \Cref{sec:realizability_proportional} for more details on the realizability of distributional pairs using this fixing method).
Finally, we checked if this sequence pair was realizable using \Cref{thm:gale-ryser}.
For each distribution pair and parameter combination, we sampled 100 sequence pairs.
We discretized every parameter into 61 equally-spaced values, with the exception of the negative binomial distribution, which we discretized in log-space for visualization purposes and swept parameter values across this range. 

As seen in \Cref{fig:realizability}, some distributional combinations are always realizable (after ensuring equality of sequence sums).
These tend to be the most homogeneous of the combinations (e.g., Poisson edge sizes).
While one might expect that the plot is symmetric between distributional pairs, we note that while the number of nodes is fixed, the number of edges changes to match the degree sequence sum in expectation.
\Cref{fig:realizability} suggests that realizability is far more sensitive to the distribution of edge sizes than to the degree distribution, as evidenced by more variation between each row than between each column via ocular regression.
As one might expect, heterogeneous distributions tend to be less realizable and indeed, pairs including  either power law or a negative binomial degree or edge size distribution have the lowest rates of realizability on average.

\subsection{Sampling gap} \label{sec:sampling-gap}

\begin{figure*}[ht]
    \centering
    \includegraphics[width=\linewidth]{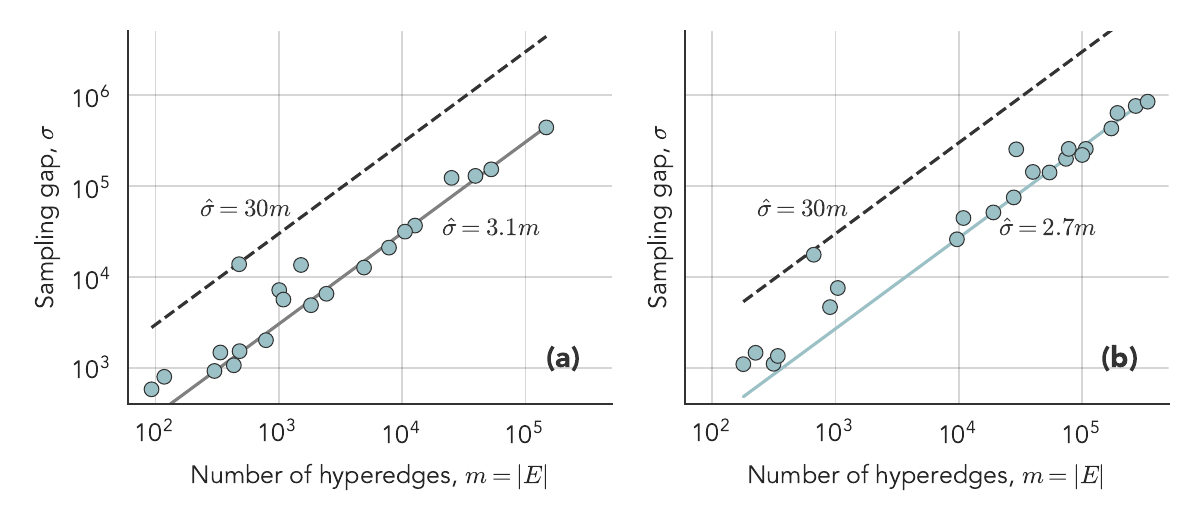}
    \caption{
        \textbf{Estimates of the sampling gap $\gap$ for configuration model MCMC.} Here, we plot the sampling gap with respect to the number of hyperedges for (a) simple hypergraphs; i.e., hypergraphs without multiedges and (b) multi-hypergraphs; i.e., hypergraphs including multiedges. In both (a) and (b), the straight lines and accompanying equations are least-squares linear fits of $\gap$ with respect to $|E|$.
    }
    \label{fig:sampling_gap}
\end{figure*}

We estimate the sampling gap for a corpus of empirical hypergraphs using the method described in \Cref{sec:mcmc-heuristics}.\footnote{Descriptive statistics of the corpus, including our estimates of the sampling gap and burn-in time, are provided in \Cref{table:stats}.}
This corpus contained hypergraphs with multiedges.
Certain studies restrict themselves to simple  hypergraphs (hypergraphs without loopy edges or multiedges); we therefore estimate gaps both for original data sets and for simple hypergraphs obtained by consolidating multiedges into a single edge.
For each empirical hypergraph, we begin by performing $10^3 \times |E|$ edge shuffles to fully mix the hypergraph as done in Ref.~\cite{dutta_sampling_2024}.
Now, assuming a fully-mixed hypergraph, we attempt to calculate the decorrelation time as discussed in \Cref{sec:mcmc-heuristics}. 
We start with an estimate $\hat{\gap} = 0$ and increment by $0.1|E|$ every time we fail to reject the null hypothesis that the sequence of summary statistics is uncorrelated at lag 1.
If we reject the null hypothesis, we increment $\hat{\gap}$ and repeat until we fail to reject the null hypothesis and declare that the chain is sufficiently decorrelated.
For each estimate of the sampling gap, we run 10 chains and permit at most one chain to fail for a valid estimate of the sampling gap; if two or more chains fail then we continue to increment $\hat{\gap}$. 

As seen in \Cref{fig:sampling_gap}, there is a strong correlation between the number of hyperedges and the estimate of the sampling gap for both simple hypergraphs and hypergraphs which include multiedges.
This relationship is approximately linear in both cases; we plot a least-squares estimate of the linear relationship in both panels of \Cref{fig:sampling_gap}.
In both panels (a) and (b), there are a small number of missing data points each, corresponding to estimates of the sampling gap which did not satisfy our decorrelation condition within the limits of available computational resources.\footnote{See \Cref{table:stats} for the omitted data sets.}
Failure here is typically due to very large edge counts or very large edge sizes. 
In several cases we were able to obtain estimates for $\hat{\gap}$ in the case of simple hypergraphs but not for the corresponding multi-hypergraph.
We also encountered the opposite case, in which we were able to obtain estimates for $\hat{\gap}$ in the case of multi-hypergraphs but not for the corresponding simple hypergraph; this occurred when the edge count was very large and few multiedges were present. 
Notable exceptions to this tightly correlated, linear trend are the \texttt{plant-pollinator-mpl-015} dataset and, for hypergraphs with multiedges, the \texttt{senate-bills} dataset (for precise values, see \Cref{table:stats}).
While each of these outlier data sets has a large maximum edge size relative to the network size, we did not find that edge size was a consistently strong predictor of observed trends in the sampling gap.
In the interest of parsimony, we therefore propose, based on our experiments, a simple linear heuristic for the sampling gap as a function of edge count: $\hat{\gap} \approx 30 m$. 
This heuristic is conservative across our data sets, and closely bounds the worst case in both simple and multi-hypergraphs. 
The harm of this conservatism is that more swaps are required to obtain a given number of approximately independent samples. 
The benefit of this heuristic is that it can be applied even in cases where estimation of the sampling gap using the method described in \Cref{sec:mcmc-heuristics} is computationally infeasible.

\subsection{Burn-in Time} \label{sec:burn-in}

\begin{figure*}[h]
    \centering
    \includegraphics[width=\linewidth]{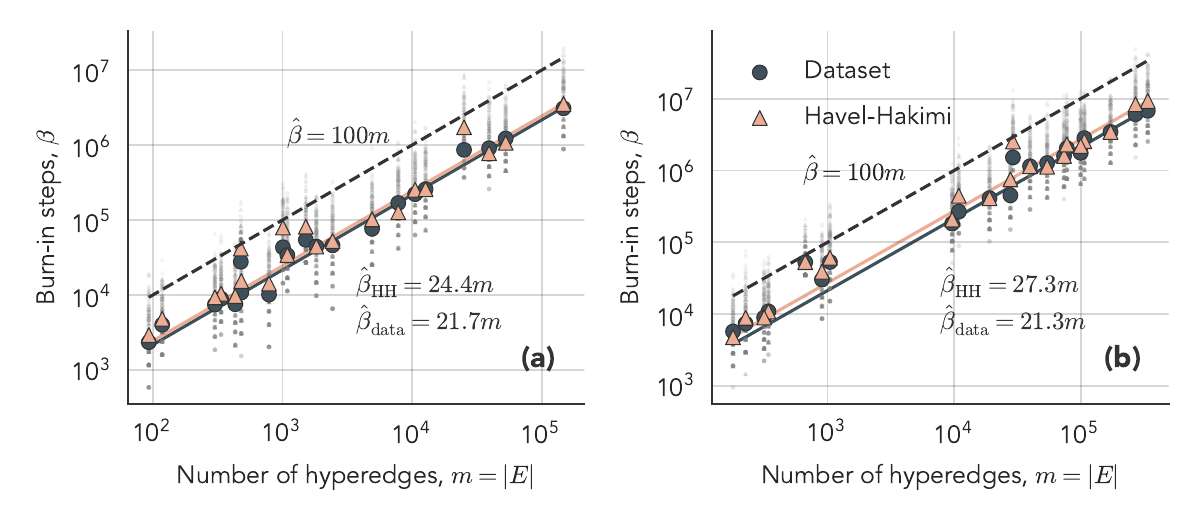}
    \caption{\textbf{Estimates of the burn-in time of the configuration model MCMC.} Here, we plot the burn-in time with respect to the number of hyperedges for (a) simple hypergraphs; i.e., hypergraphs without multiedges and (b) multi-hypergraphs; i.e., hypergraphs including multiedges. In both (a) and (b), the straight lines and accompanying equations are a linear regressions of $\burn$ with respect to $|E|$.}
    \label{fig:burn_in}
\end{figure*}

As discussed in \Cref{sec:mcmc-heuristics}, we first need to compute the sampling gap to quantify the characteristic timescale on which the hypergraph changes.
With an estimate $\hat{\gap}$ in hand, we now aim to estimate the burn-in time $\burn$ and develop a similar, simple, conservative heuristic estimate which can be applied directly. 
Direct MCMC-based estimates of $\burn$ are computationally much cheaper than estimates of $\hat{\gap}$, and we therefore form more independent estimates. 
Since in some cases we were unable to obtain an MCMC-based estimate of the sampling gap, however, $\hat{\gap}$, we have fewer MCMC-based estimates of the burn-in time $\burn$.
We estimated the burn-in time under two choices of initial hypergraph $H_0$. 
In the first condition, we used the empirical hypergraph as the initial hypergraph $H_0$.
In the second, we extracted the degree and edge-size sequences from the empirical hypergraph and used the bipartite Havel-Hakimi algorithm (\Cref{alg:bipartite_havel_hakimi}) to construct a new initial hypergraph $H_0$.
For each dataset and construction procedure, we generated 100 independent estimates of the burn-in, which are plotted in \Cref{fig:burn_in}.
We also plot the median of the distribution of estimates.
Similarly to the case of the sampling gap $\hat{\gap}$, we see a strong, approximately linear relationship between the number of edges and the burn-in time $\burn$, which we estimate directly using least-squares regression on the medians. 
In \Cref{fig:burn_in}, we see two trends from our lines of best-fit: first, the burn-in time is consistently longer for initial hypergraphs constructed using \Cref{alg:bipartite_havel_hakimi} compared with an empirical dataset and second, the lines of best fit are fairly consistent when comparing simple hypergraphs and those with multiedges.
The line $\hat{\burn}=100 m$ is an upper bound on the median estimate for all of our studied data sets, and therefore we propose this as a simple heuristic for the burn-in time of the configuration model MCMC.

\section{Case Study: Distributional Fidelity and Expansion Eigenvalues of Hypergraphs} \label{sec:case-study}

\begin{figure*}[h]
    \centering
    \includegraphics[width=\linewidth]{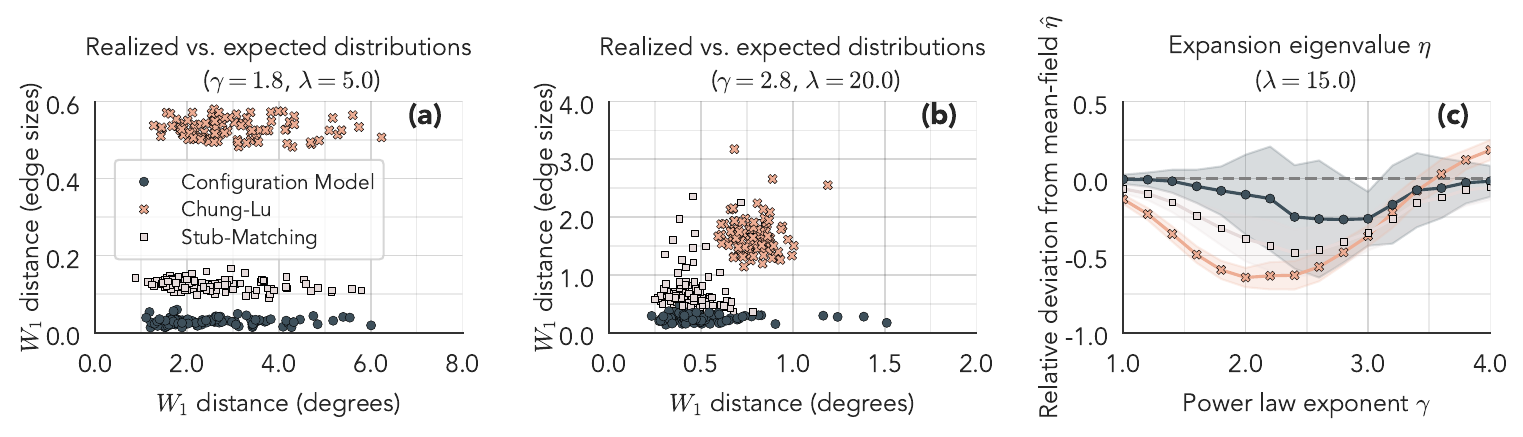}
    \caption{
        (a)-(b). 1-Wasserstein (earth-mover's) distance between expected theoretical and realized distributions of degrees and edge sizes for our proposed configuration model pipeline, the Chung-Lu model, and stub-matching. 
        Each point represents a single sampled hypergraph with $n = 10^3$ nodes and number of edges $m$ determined by the target degree and edge size distributions.
        The target degree distribution is a power law with exponent $\gamma$ and the target edge-size distribution is a Poisson with mean $\lambda$.
        We show two parameter combinations and sample 100 independent hypergraphs for each combination and distributional sampling method.
        (c): Relative deviation of the realized expansion eigenvalue $\eta$ \cite{landry_hypergraph_2022} from its mean-field approximation, for fixed $\lambda = 15.0$ and varying $\gamma$. 
        Solid lines with markers give the average across 100 realizations for each method; the shaded area is one standard deviation from the mean. 
    }
    \label{fig:case-study-fidelity}
\end{figure*}

    Because of the need for MCMC, configuration model sampling is considerably more computationally expensive than sampling from other random graph ensembles that aim to express properties of the degree and edge-size distributions, such as the Chung-Lu model \cite{chung_average_2002} or bipartite stub-matching.
    In this section, we argue that there is a payoff to this effort in the context of distributional sampling. 
    This payoff is in the form of fidelity to the target distributions: configuration model sampling leads to hypergraphs with structure more faithful to the concept of ``random graph with specified degree and edge-size distributions'' than other methods.

    We consider the distributional sampling problem with parameterized target distributions.  
    In this problem, we aim to sample a hypergraph with target degree distribution $p_{\degree}(\cdot;\theta)$ and target edge size distribution $p_{\edgesize}(\cdot;\phi)$, where $\theta$ and $\phi$ are parameters of these distributions. 
    After applying some sampling algorithm, we obtain a hypergraph $H$ with empirical degree distribution $\hat{p}_\degree(\cdot)$ and empirical edge size distribution $\hat{p}_\edgesize(\cdot)$. 
    A desirable property of the sampling algorithm is that $\hat{p}_\degree(\cdot)$ is close to $p_\degree(\cdot;\theta)$ and $\hat{p}_\edgesize(\cdot)$ is close to $p_\edgesize(\cdot;\phi)$ under some definition of distributional proximity. 
    This proximity is necessary, for example, to relate theoretical properties of the target distributions (e.g. in mean-field analyses) to the behavior of simulations and data analyses performed on the sampled hypergraph. 
    As discussed previously, one approach to the distributional sampling problem is to sample degree and edge-size sequences $\degreesequence$ and $\edgesizesequence$ from the target distributions $p_\degree(\cdot;\theta)$ and  $p_\edgesize(\cdot;\phi)$; we then sample from the configuration model $\configurationmodel_{\degreesequence,\edgesizesequence}$ to produce one or more hypergraphs. 

    The primary constraint when sampling $(\degreesequence, \edgesizesequence)$ pairs from target distributions $p_\degree$ and $p_\edgesize$ is that the resulting pair must satisfy \cref{eq:stub-compatibility}. 
    Importantly, this problem is over-constrained: one can specify the number of nodes $n$, the number of edges $m$, the degree distribution $p_\degree$, and the edge size distribution $p_\edgesize$, but doing so independently will likely run afoul of \cref{eq:stub-compatibility}.
    In our implementation, we set the number of nodes $n$ as well as the two distributions $p_\degree$ and $p_\edgesize$, allowing the number of edges $m$ to vary as a function of these inputs. 
    We form $\degreesequence$ as $n$ independent samples from $p_\degree$.
    We then choose $m = \left\lfloor\frac{\degreesequence^\top \vones_{(n)}}{\langle \edgesize\rangle} \right\rceil$, where $\degreesequence^\top \vones_{(n)}$ is the sum of the degrees and $\langle \edgesize\rangle$ is the expected edge size under $p_\edgesize$.
    Finally, we perform rejection sampling, picking $m$ independent samples from $p_\edgesize$ to form $\edgesizesequence$, accepting only those sequences for which $\degreesequence^\top \vones_{(n)} = \edgesizesequence^\top \vones_{(m)}$.
    There are many possible alternative approaches, including sampling $\edgesizesequence$ first with a fixed number of edges $m$ and choosing $n$ rather than $m$ to satisfy \cref{eq:stub-compatibility}.
    Doing so, however, runs a risk of requiring many rejections in the case that $p_\degree$ is heavy-tailed and therefore fails to concentrate around its mean. 
    Our chosen approach requires fewer rejections in practice, since heavy-tailed degree distributions are common in empirical hypergraphs, while heavy-tailed edge-size distributions are not. 

    We compare this pipeline to two common competitors, both of which also begin by sampling degree $\degreesequence$  and edge-size sequence $\edgesizesequence$ from the target distribution as specified above. 
    \begin{itemize}
        \item In our proposed \textbf{configuration model} sampling pipeline, we first modify the edge-size sequence $\edgesizesequence$ if necessary by iterating \Cref{alg:fix}, producing a graphical pair. 
        We then initialize a hypergraph with the target degree- and edge-size sequence using the bipartite Havel-Hakimi algorithm (\Cref{alg:bipartite_havel_hakimi}). 
        We then use the heuristics proposed in the previous section to give conservative upper estimates of the burn-in time and sampling gap in order to obtain a single sample. 
        \item Aksoy et al. \cite{aksoy_measuring_2017} propose a \textbf{bipartite Chung-Lu} \cite{chung_average_2002} algorithm for sampling bipartite graphs and hypergraphs. 
        In their bipartite Chung-Lu model, we let $\bar{x} = \sum_i d_i$ be the expected number of desired stubs. 
        Between each node $i$ and edge $j$, we place an edge with probability $\max \left\{d_i s_j / \bar{x}, 1\right\}$. 
        An alternative ``fast'' version of this algorithm fixes a total number of stubs $\bar{x}$ and then samples $\bar{x}$ node-edge pairs independently with probability proportional to $d_i s_j$; this version is faster because it does not require sweeping over all node-edge pairs, but may generate degenerate edges in which the same node appears multiple times.
        A version of this algorithm based on grasshopping \cite{ramani_coinflipping_2019} is implemented in XGI via the \texttt{chung\_lu\_hypergraph} function; it is this function that we use in our experiments below. 
        Importantly, models of Chung-Lu type preserve the target degree and edge-size sequences asymptotically and in expectation, rather than exactly. 
        \item Another common approach for sampling from models with target degree and edge-size sequences is \textbf{stub-matching}. 
        We use a simple implementation of stub-matching on the bipartite graph, randomly pairing node-stubs and edge-stubs. 
        If a node appears multiple times in the same edge (degeneracy), we delete copies of the node in that edge until only one copy remains.
    \end{itemize}
    In this experiment, we set $p_{\degree}(\cdot;\theta)$ to be a power law distribution with exponent $\gamma$ and $p_{\edgesize}(\cdot;\phi)$ to be a Poisson distribution with mean $\lambda$. 
    We perform 100 independent samples of hypergraphs with $n = 1,000$ nodes and number of edges $m$ depending on the values of $\gamma$ and $\lambda$. 

    We aim to assess these three models in terms of how ``faithful'' the resulting hypergraphs are to the target distributions $p_{\degree}(\cdot;\theta)$ and $p_{\edgesize}(\cdot;\phi)$. 
    Our first measure of distributional fidelity directly compares the empirical distributions $\hat{p}_{\degree}(\cdot;\theta)$ and $\hat{p}_{\edgesize}(\cdot;\phi)$ of the realized hypergraphs to targets via the 1-Wasserstein (earth-mover's) distance: 
    \begin{align*}
        W_1(\hat{p}, p) = \sum_{\ell} \abs{F_{\hat{p}}(\ell) - F_p(\ell)}\;,
    \end{align*}
    where $F_p$ is the CDF of the distribution $p$ and $\ell$ ranges over the union of the supports of $p$ and $\hat{p}$; we compute this measure for both the degree and edge-size sequences. 
    We show this measurement for two sample parameter settings in \Cref{fig:case-study-fidelity}(a-b). 
    In panel (a), there is little systematic difference in the fidelity of the \emph{degree} distributions between the three sampling methods; there is, however, a major discrepancy in the edge-size distributions: configuration model sampling has the lowest discrepancy, followed by stub-matching and Chung-Lu in a distant third. 
    In the parameter regime of panel (b) we also observe some systematic differences in the degree distributions. 
    Here, stub-matching tends to realize the degree sequences closest to target. 
    Configuration-model sampling is close behind with a few major outliers, while Chung-Lu generates systematically larger discrepancies in the degree sequence. 
    On edge-size sequences, configuration-model sampling again leads to the smallest discrepancies, followed by stub-matching and the Chung-Lu model. 
    
    We also consider a macroscopic structural measure: the expansion eigenvalue \cite{higham_epidemics_2021,landry_hypergraph_2022}. 
    The unweighted expansion eigenvalue $\eta$ of a hypergraph $H$ is defined as the leading eigenvalue of the unweighted adjacency matrix of the clique expansion of $H$. 
    This eigenvalue plays a key role in the study of spreading processes on networks; for example, in a simple hypergraph SIS model, the expansion eigenvalue $\eta$ and the recovery rate fully determine whether a contagion goes extinct or becomes endemic on the hypergraph \cite{higham_epidemics_2021}.
    Landry and Restrepo \cite{landry_hypergraph_2022} give an analytic description of this eigenvalue under mean-field assumptions in terms of the \emph{degree-size correlation matrix} $\mathbf{K}$. 
    Computation of $\mathbf{K}$ requires second moments of the degree sequence, which are not available in our setting. 
    We therefore derive a mean-field description of $\mathbf{K}$ purely in terms of the target degree and edge-size distributions: as we show in \Cref{sec:mean-field-K}, its entries can be estimated as 
    \begin{align}
        k_{\ell h} = (\ell-1) h \,p_\edgesize(h)\frac{\average{\degree^2}}{\average{\degree}\average{\edgesize}}\;, \label{eq:mean-field-K}
    \end{align}
    where  the moments are computed with respect to the corresponding target probability distributions. 
    We compute the mean-field estimate $\bar{\eta}$ of the expansion eigenvalue as the eigenvalue of this estimate for $\mathbf{K}$. 
    Since a standard use case for sampling from null random graph models is to validate mean-field estimates, we measure the ability of each of our three sampling schemes to approximate this mean-field eigenvalue in \Cref{fig:case-study-fidelity}(c). 
    We show results for a fixed value of the mean edge size $\lambda = 15$ as we vary the power law exponent $\gamma$ of the degree distribution. 
    We find that configuration model sampling tends to produce the smallest average error in estimating the mean-field expansion eigenvalue in the region $1 \leq \gamma \leq 3$, though the variance of this estimate can be high, especially in the region $2 \leq \gamma \leq 3$. 
    Stub matching and Chung-Lu methods tend to have much lower variances but also to consistently underestimate $\eta$ by as much as $75\%$ in the region $2.0 \leq \gamma \leq 2.5$.  
    An expected outcome of such a discrepancy is that in a batch of simulations built on Chung-Lu hypergraphs in this parameter regime, an epidemic transition expected to occur at an infection rate $\beta$ might instead occur near $4 \times \beta$.  
    In contrast, our proposed configuration-model based pipeline would tend to produce observed transitions closer to $1.1\times \beta$.

\section{Discussion} \label{sec:discussion}

    The hypergraph configuration model is a tool for studying random hypergraphs with specified degree and edge-size properties.
    We have proposed a computational pipeline to support the use of hypergraph configuration models in simulation and data analysis.

    First, we have developed a set of heuristics, extending the work of Ref.~\cite{dutta_sampling_2024}, for estimating the burn-in period and sampling gap. 
    These heuristics enable the researcher to draw samples from the configuration model without the need to perform manual assessments of Markov chain stationarity. 
    To supplement these heuristics, we also give regression-based estimates for the burn-in time and sampling gap; these estimates are linear in the number of edges, enabling scalable configuration-model sampling even on relatively large data sets. 

    Second, we have offered a formal set of tools for using the configuration model to solve the problem of \emph{distributional sampling}, in which we aim to sample a hypergraph with specified degree and edge-size distributions. 
    This problem, though somewhat less constrained than exact sampling from the configuration model, still poses complexities. 
    As we show, a workflow that proceeds by sampling sequences $\degreesequence$ and $\edgesizesequence$ from the target distributions, repairing them when necessary to enforce realizability, and then sampling from the configuration model with these sequences can produce hypergraphs which more closely match the target distributions than several popular competitors.
    We also argue that this increased fidelity can lead to qualitatively different conclusions in simulations and mean-field analysis of dynamical processes on hypergraphs.

    There are many interesting directions of future work. 
    First, there have been several recent proposals for algorithms for sampling from configuration models for directed hypergraphs~\cite{kraakman_uniformly_2026,abuissa_dinghy_2026,contreras-catalan_homerun_2026} and their generalizations~\cite{chodrow_annotated_2020}.  
    Developing sampling heuristics, realizability repair algorithms, and estimates of distributional fidelity for different distributional sampling schemes would be an important extension of the present work.
    In addition, one may be able to tighten our proposed heuristic bounds for the sampling gap $\gap$ and burn-in time $\burn$, given a larger corpus of empirical hypergraphs and a regression involving more structural measures.

    A second direction of further investigation concerns the fidelity of distributional sampling. 
    A wide range of results in network and hypergraph theory are framed in settings in which the degree and edge-size distributions $p_k(\cdot;\theta)$ and $p_s(\cdot;\phi)$ are specified and the hypergraph is ``otherwise random.''
    To perform simulations that support these theoretical results, it is necessary to sample hypergraphs whose empirical degree and edge-size distributions are close to the target distributions.
    Our results here suggest that this latter task may be surprisingly challenging to realize in practice: common sampling schemes can produce hypergraphs whose empirical degree and edge-size distributions are far from the target distributions, which can in turn lead to gaps between simulations and theoretical predictions.
    A more systematic investigation of the fidelity of different distributional sampling schemes, and a taxonomy of the theoretical results which are sensitive to these differences, would be a valuable contribution to the field.

\section*{Data availability}

All code used to generate the results in this study are available on \href{https://github.com/nwlandry/hypersample}{Github} and at Ref.~\cite{landry_code_2026}

    \acknowledgments{\acknowledgementsText}

    \bibliographystyle{plain}
    \bibliography{references}

    \appendix

    \section{Bipartite Havel-Hakimi algorithm \label{sec:bipartite_havel_hakimi}}
    Here, we describe the bipartite Havel-Hakimi algorithm in detail.
    This algorithm assumes that $\degreesequence$ and $\edgesizesequence$ have matching sums and that the sequence pair is graphical.

    \begin{algorithm2e}
        \caption{Bipartite Havel-Hakimi algorithm~\cite{arafat_construction_2020}}
        \label{alg:bipartite_havel_hakimi}
        \DontPrintSemicolon
        \KwIn{${\degreesequence} = [\degree_1,\dots,\degree_N]^T$, ${\edgesizesequence} = [\edgesize_1,\dots,\edgesize_M]^T$}
        \KwOut{$H=(V, E)$}

        $V = \{ i \ | \ i=1,\dots,|{\degreesequence}|\}$\;
        \texttt{// Reverse sort the degree vector and the edge size vector}\;
        $\boldsymbol{\alpha} = \text{reverse argsort}({\degreesequence})$\;
        ${\degreesequence} = {\degreesequence}_{\boldsymbol{\alpha}}$\;

        ${\edgesizesequence} = \text{reverse sort}({\edgesizesequence})$\;

        \texttt{// Remove any isolated nodes}\;
        $\boldsymbol{\nu} = [i \ | \degree_i > 0, \ i=1,\dots,N]^T$\;
        $\boldsymbol{\alpha} = \boldsymbol{\alpha}_{\boldsymbol{\nu}}$\;
        ${\degreesequence} = {\degreesequence}_{\boldsymbol{\nu}}$\;

        $E = \emptyset$ \texttt{// empty multiset of sets}\;
        
        \For{$\sigma \in {\edgesizesequence}$}
        {
            $e = \{\alpha_i \ | \ i=1,\dots,\sigma\}$\;
            $E\leftarrow E + e$\;
            
            \For{$i \in e$}
            {
                ${\degreesequence}_i \leftarrow {\degreesequence}_i - 1$
            }
            \texttt{// Reverse sort the degree vector}\;
            $\boldsymbol{\alpha} = \text{reverse argsort}({\degreesequence})$\;
            ${\degreesequence} = {\degreesequence}_{\boldsymbol{\alpha}}$\;
            
            \texttt{// Remove any isolated nodes}\;
            $\boldsymbol{\nu} = [i \ | \degree_i > 0, \ i=1,\dots,N]^T$\;
            $\boldsymbol{\alpha} = \boldsymbol{\alpha}_{\boldsymbol{\nu}}$\;
            ${\degreesequence} = {\degreesequence}_{\boldsymbol{\nu}}$\;
            
        }
        \KwRet $H = (V, E)$\;
    \end{algorithm2e}

\section{Online computation of uniform hypergraph degree assortativity} \label{sec:assortativity-updates}

    In this section, we describe online updates used to efficiently calculate the uniform hypergraph degree assortativity \cite{chodrow_configuration_2020}. 
    Chodrow defines a general class of assortativities as Spearman correlation coefficients. 
    For each edge $e \in E$, fix a probability distribution $p^{(e)}_{U,V}$ over ordered pairs of nodes; we think of $p^{(e)}_{U,V}$ as representing a process by which we select two nodes from an edge. 
    To each node $u$, we endow a scalar $r_u$; for degree assortativity, we assume that $r_u$ is node $u$'s degree.
    We then define the quantities 
    \begin{align*}
        \mu_{UV} &= \frac{1}{m}\sum_{e \in E} \sum_{u, v \in \binom{e}{2}} p^{(e)}_{U,V}(u, v) r_u r_v \\ 
        \mu_{U}    &= \frac{1}{m}\sum_{e \in E} \sum_{u \in e}p^{(e)}_{U}(u)r_u \\ \
        \mu_{V}    &= \frac{1}{m}\sum_{e \in E} \sum_{v \in e}p^{(e)}_{V}(v)r_v \\ 
        \mu_{U}^2  &= \frac{1}{m}\sum_{e \in E} \sum_{u \in e}p^{(e)}_{U}(u)r^2_u \\ \
        \mu_{V}^2  &= \frac{1}{m}\sum_{e \in E} \sum_{v \in e}p^{(e)}_{V}(v)r^2_v\;.
    \end{align*}
    Here $p^{(e)}_U(u) = \sum_{v \in E} p^{(e)}_{U,V}(u, v)$ and $p^{(e)}_V(v) = \sum_{u \in E} p^{(e)}_{U,V}(u, v)$ are the marginal distributions of $p^{(e)}_{U,V}$. 
    Define $\sigma_U^2 = \mu_U^2 - (\mu_U)^2$. 
    The correlation coefficient (assortativity) is then 
    \begin{align*}
        s = \frac{\mu_{UV} - \mu_U\mu_V}{\sqrt{\sigma_U^2 \sigma_V^2}}\;. 
    \end{align*}
    We can compute the assortativity $s$ by storing the terms $\mu_{UV}$, $\mu_U$, $\mu_V$, $\mu_U^2$, and $\mu_V^2$. 
    The five terms appearing in the definition of $s$ all require summation over the edge set $E$, which would be prohibitive to recompute at each update step. 
    Since each step of MCMC chains only two edges, we can update these terms efficiently. 
    Let $H'$ be the result of performing an edge swap on $H$, which swaps edges $e, f$ to produce new edges $e', f'$. 
    Then, we have 
    \begin{align*}
        \mu'_{UV} - \mu_{UV} = \frac{1}{m}\sum_{h \in \{e,f\}} \left(\sum_{u, v \in \binom{h'}{2}} p_{U,V}^{(h')}(u,v) r_ur_v - \sum_{u, v \in \binom{h}{2}} p_{U,V}^{(h)}(u,v) r_ur_v\right)\;,
    \end{align*}
    with similar updates for the other four terms.

\section{Mean-field approximation of \texorpdfstring{$\mathbf{K}$}{K}} \label{sec:mean-field-K}

The expression given by Landry and Restrepo~\cite{landry_hypergraph_2022} for the entries of the degree-size correlation matrix is 
\begin{align}
    k_{\ell h} = (\ell-1)\frac{\average{\degree^{(\ell)}\degree^{(h)}}}{\average{\degree^{(\ell)}}}\;, \label{eq:degree-size-correlation-matrix}
\end{align}
where $\degree^{(\ell)}$ denotes the number of edges of size $\ell$ incident to a uniformly random node and where $\average{\cdot}$ denotes an empirical average over nodes. 
Directly evaluating this expression requires knowledge of the size-specific degrees $\degree^{(\ell)}$ and $\degree^{(h)}$ for each node.
To obtain a mean-field approximation for the setting of distributional sampling, we must approximate these quantities based on the target degree and edge size distributions $p_\degree$ and $p_\edgesize$.
We assume that the expected number of edges of size $\ell$ incident to a uniformly random node $i$ is proportional to $\degree_i$ and that the probability that a uniformly random edge-stub belongs to an edge of size $\ell$ is $\ell p_\edgesize(\ell)/\average{\edgesize}$. 
We therefore estimate 
\begin{align*}
    \average{\degree^{(\ell)}} &\approx \average{\degree}\frac{\ell p_\edgesize(\ell)}{\average{\edgesize}}\;.
\end{align*}
We similarly approximate the product of size-specific degrees as
\begin{align*}
    \average{\degree^{(\ell)}\degree^{(h)}} &\approx \average{\degree^2}\frac{\ell p_\edgesize(\ell)}{\average{\edgesize}}\frac{h p_\edgesize(h)}{\average{\edgesize}}\;.
\end{align*}
Inserting these estimates into Eq.~\eqref{eq:degree-size-correlation-matrix} yields the mean-field approximation in Eq.~\eqref{eq:mean-field-K}.

\section{Fixes required to match degree sums}\label{sec:uniform_fixes}

\begin{figure*}
    \centering
    \includegraphics[width=\linewidth]{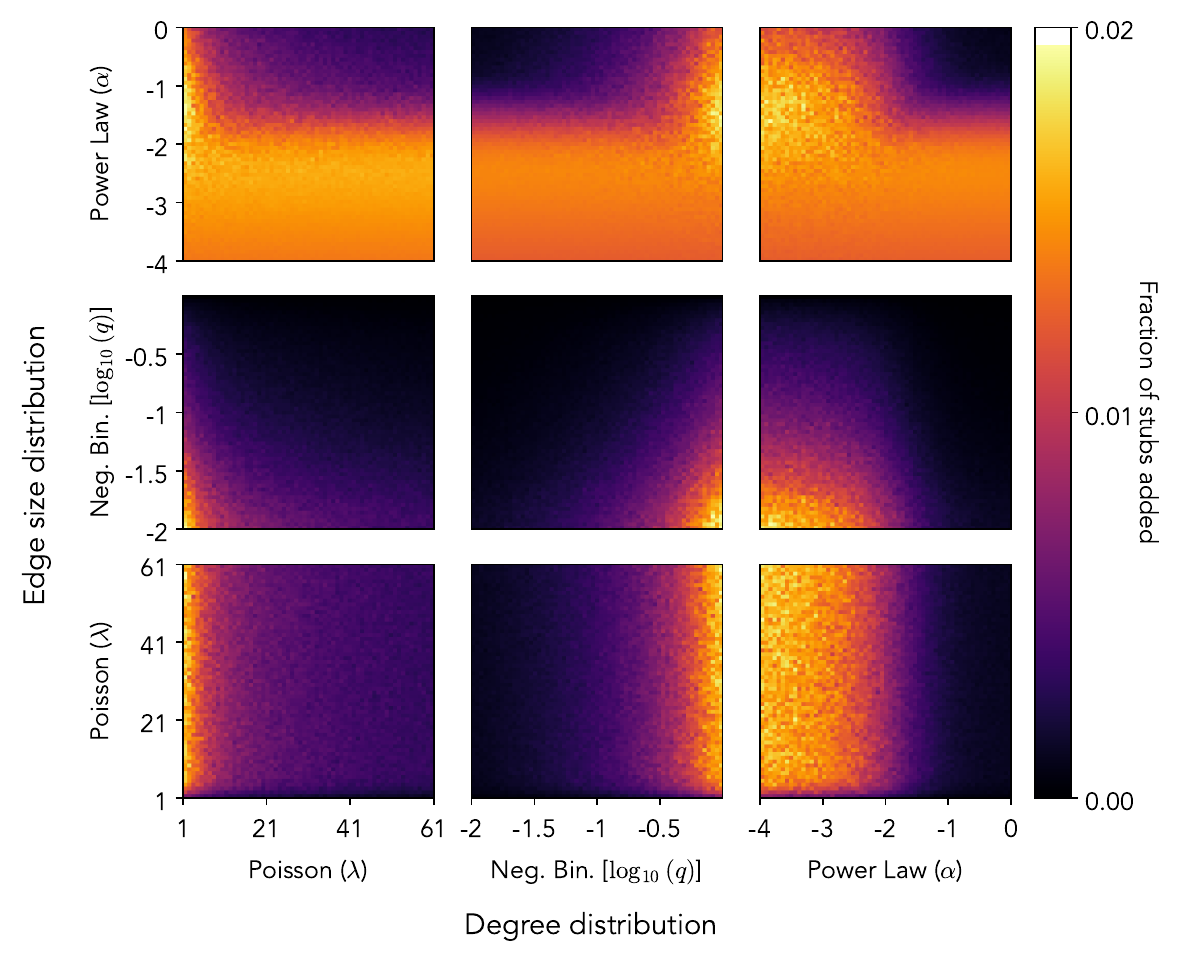}
    \caption{Caption}
    \label{fig:fixes}
\end{figure*}

Before determining whether a sequence pair is realizable by Gale-Ryser or repairing this sequence pair using \Cref{alg:fix}, we assume that the sequence sums match.
This is not true for many of the pairs sampled from specified target distributions.
As previously mentioned, we sample stubs uniformly at random with replacement from the sequence with fewer stubs until the sequence sums match.
We follow the same procedure used to generate \Cref{fig:realizability} to quantify the fraction of stubs added relative to the larger sum.
Across all distributions and parameter values, the maximum fraction of stubs added was less than 2\% as shown in \Cref{fig:fixes}.
The number of fixes required counterintuitively increases with more homogeneous distributions, perhaps due to finite size effects.

\subsection{Realizability of sequence pairs with proportional fixes}\label{sec:realizability_proportional}

\begin{figure*}[ht]
\centering
\includegraphics[width=\linewidth]{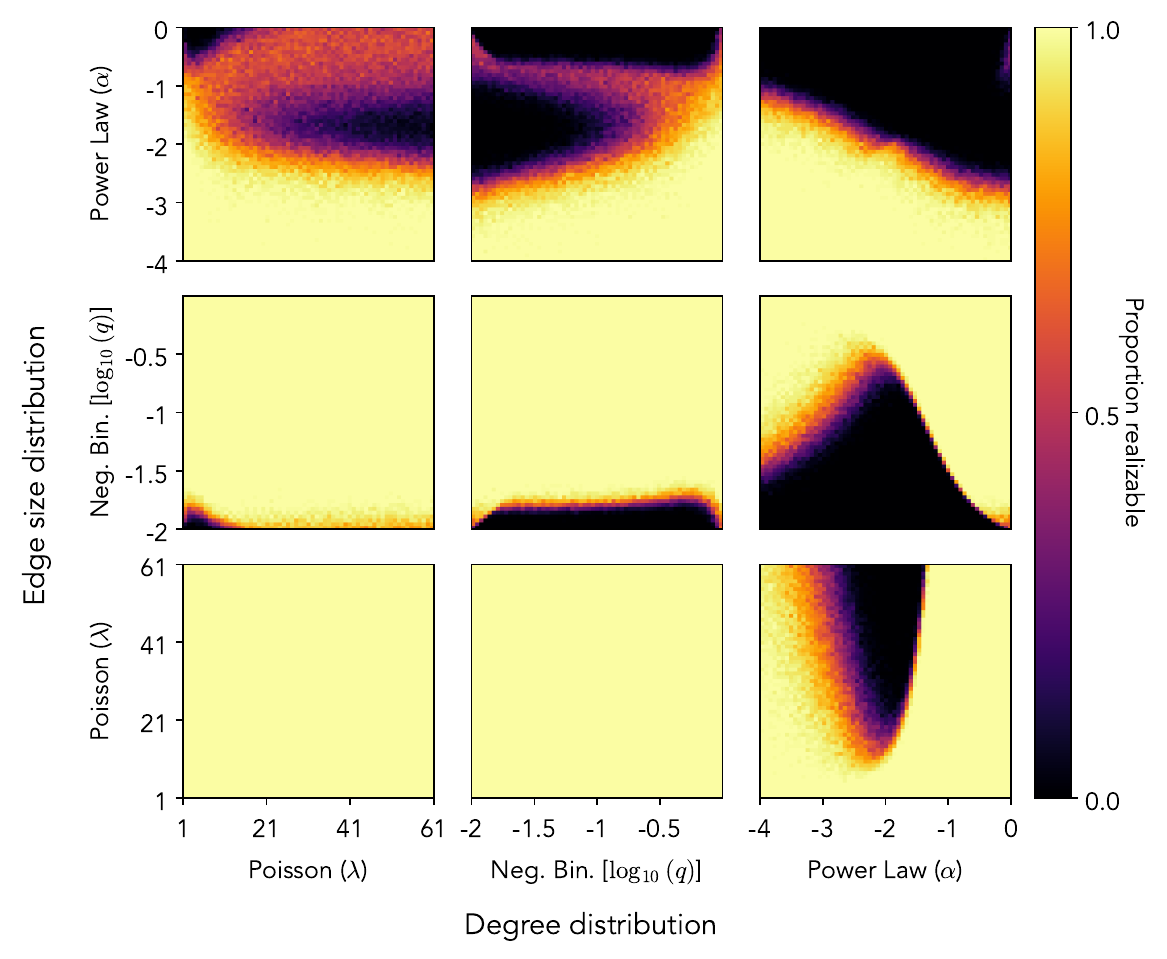}
\caption{
    \textbf{The realizability of degree and edge-size distribution pairs.} We fix non-matching degree sums by sampling stubs proportional to the empirical distribution of the original sequence. Here, the horizontal axis labels specify the type of degree distribution and the vertical axis labels specify the type of edge size distribution. Each plot quantifies the fraction of realizable sequence pairs for a given pair of distributions and a range of parameter values for each distribution.
}
\label{fig:realizability_proportional}
\end{figure*}

Here, we quantify the realizability of combinations of distributional pairs while fixing the sequence sums by adding stubs proportional to the original degree sequence.
In \Cref{fig:realizability_proportional}, we see largely the same trends displayed in \Cref{fig:realizability}, but is less realizable overall.

\newpage
\section{Network statistics and MCMC parameter estimates}

Here we report the network statistics for each hypergraph in our corpus of empirical hypergraphs.
Because our algorithm yields a single estimate of the sampling gap in contrast to the burn-in which is determined from an ensemble of burn-in estimates, we only report sampling gap in addition to number of nodes and hyperedges.

\begin{table}[h]
\centering
\begin{tabular}{@{}lrrrrr@{}}
\toprule
Dataset & \(|V|\) & \(|E|\) & \(|\widetilde{E}|\) & \(\sigma_{E}\) & \(\sigma_{\widetilde{E}}\) \\
\midrule
\texttt{congress-bills} & 1,718 & 282,049 & 105,733 & - & - \\
\texttt{contact-high-school} & 327 & 172,035 & 7,818 & 430,075 & 21,087 \\
\texttt{contact-primary-school} & 242 & 106,879 & 12,704 & 256,488 & 36,830 \\
\texttt{diseasome} & 516 & 903 & 481 & 4,680 & 1,536 \\
\texttt{disgenenet} & 12,368 & 2,261 & 2,069 & - & - \\
\texttt{email-enron} & 148 & 10,885 & 1,514 & 44,608 & 13,590 \\
\texttt{email-eu} & 1,005 & 235,263 & 25,148 & - & 123,186 \\
\texttt{hospital-lyon} & 75 & 27,834 & 1,824 & 75,141 & 4,914 \\
\texttt{house-bills} & 1,494 & 60,987 & 54,933 & - & - \\
\texttt{house-committees} & 1,290 & 341 & 336 & 1,360 & 1,485 \\
\texttt{hypertext-conference} & 113 & 19,036 & 2,434 & 51,381 & 6,561 \\
\texttt{invs13} & 92 & 9,644 & 787 & 26,028 & 2,028 \\
\texttt{invs15} & 232 & 73,822 & 4,909 & 199,314 & 12,740 \\
\texttt{kaggle-whats-cooking} & 6,714 & 39,774 & 39,243 & 143,172 & 129,492 \\
\texttt{malawi-village} & 86 & 99,942 & 432 & 219,868 & 1,075 \\
\texttt{ndc-classes} & 1,161 & 49,726 & 1,090 & - & 5,668 \\
\texttt{ndc-substances} & 5,556 & 112,919 & 10,273 & - & - \\
\texttt{plant-pollinator-mpl-015} & 131 & 666 & 477 & 17,622 & 13,865 \\
\texttt{plant-pollinator-mpl-016} & 26 & 179 & 93 & 1,105 & 585 \\
\texttt{plant-pollinator-mpl-049} & 37 & 225 & 118 & 1,474 & 803 \\
\texttt{plant-pollinator-mpl-062} & 456 & 1,044 & 1,008 & 7,592 & 7,200 \\
\texttt{recipe-rec} & 9,271 & 77,733 & 74,870 & 256,509 & - \\
\texttt{science-gallery} & 10,972 & 338,765 & 52,706 & 846,900 & 152,830 \\
\texttt{senate-bills} & 294 & 29,157 & 21,721 & 253,605 & - \\
\texttt{senate-committees} & 282 & 315 & 301 & 1,116 & 930 \\
\texttt{sfhh-conference} & 403 & 54,305 & 10,541 & 141,180 & 31,620 \\
\texttt{tags-ask-ubuntu} & 3,029 & 271,233 & 147,222 & 759,444 & 441,660 \\
\texttt{tags-math-sx} & 1,629 & 822,059 & 170,476 & - & - \\
\texttt{threads-ask-ubuntu} & 125,602 & 192,947 & 166,999 & 636,702 & - \\
\texttt{threads-math-sx} & 176,445 & 719,792 & 595,749 & - & - \\
\bottomrule
\end{tabular}
\caption{From left to right: Node, hyperedge, and unique hyperedge counts for our corpus of empirical hypergraphs \cite{landry_xgi_2023} along with our estimates of the sampling gap for simple hypergraphs and hypergraphs with multiedges.}
\label{table:stats}
\end{table}

\end{document}